\pdfoutput=1
\documentclass[10pt,letterpaper]{article}

\usepackage[utf8]{inputenc}
\usepackage[T1]{fontenc}
\usepackage{newtxtext}
\usepackage[letterpaper,textwidth=6.5in,textheight=9in,top=1in,footskip=30pt]{geometry}
\usepackage{amsmath,amssymb,bm,mathtools}
\usepackage{microtype}
\usepackage{xcolor}
\usepackage{graphicx}
\usepackage{booktabs}
\usepackage{rotating}
\usepackage{placeins}
\usepackage{caption}
\usepackage[hidelinks]{hyperref}
\newcommand{\xref}[3][]{\hyperref[#3]{\textbf{#2~\ref*{#3}#1}}}
\newcommand{\xrefn}[2][]{\hyperref[#2]{\textbf{\ref*{#2}#1}}}
\newcommand{\xeq}[1]{\hyperref[#1]{\textbf{Eq.~(\ref*{#1})}}}
\newcommand{\xeqs}[1]{\hyperref[#1]{\textbf{Eqs.~(\ref*{#1})}}}
\newcommand{\xeqn}[1]{\hyperref[#1]{\textbf{(\ref*{#1})}}}

\makeatletter
\renewcommand\section{\@startsection{section}{1}{\z@}%
  {-2.0ex \@plus -0.5ex \@minus -0.2ex}{1.5ex \@plus 0.3ex}{\large\bfseries}}
\renewcommand\subsection{\@startsection{subsection}{2}{\z@}%
  {-1.8ex \@plus -0.5ex \@minus -0.2ex}{0.8ex \@plus 0.2ex}{\normalsize\bfseries}}
\renewcommand\subsubsection{\@startsection{subsubsection}{3}{\z@}%
  {-1.5ex \@plus -0.5ex \@minus -0.2ex}{0.5ex \@plus 0.2ex}{\normalsize\bfseries}}

\renewcommand{\@maketitle}{%
  \begin{center}
    {\LARGE\scshape \@title\par}
    \vskip 0.3in
    \@author
  \end{center}
  \vskip 0.15in}
\makeatother

\input{values}

\title{Platform-Independent Virtual Monoenergetic Imaging\\for Spectral CT and Virtual Imaging Trials}
\author{%
  \textbf{Dale Black}$^{\dagger}$, \textbf{Surya Naidu}$^{\dagger}$, and \textbf{Sabee Molloi}$^{*}$\\[1.5ex]
  Department of Radiological Sciences, University of California, Irvine, CA 92697, USA\\[1ex]
  $^{\dagger}$These authors contributed equally to this work and share first authorship.\\
  $^{*}$Corresponding author: \texttt{symolloi@uci.edu}}
\date{}

\begin{document}

\maketitle

\begin{center}
  {\large\scshape Abstract}
\end{center}
\begin{quote}

\noindent\textbf{Objective:}
Virtual imaging trials (VITs) compare imaging systems on simulated patients. For spectral computed tomography (CT),
they need virtual monoenergetic images (VMIs), which manufacturers form with proprietary processing. This work presents an open-source chain that forms the VMIs of any spectral CT platform with the same processing.

\medskip
\noindent\textbf{Approach:}
The proposed chain reduces noise in the counts of each ray, before they are separated into materials, and in the VMIs
after reconstruction. Both steps generalize highly constrained backprojection with local
reconstruction, and neither combines detector rows or slices. One pair of reconstruction windows per system was chosen
so that VMIs approximate the resolution and noise texture of physical scans. VMIs of simulated scans of
three clinical systems, with rapid kV switching, dual source, and photon counting, were compared with physical scans
of the same phantom on those systems.

\medskip
\noindent\textbf{Main results:}
In simulated as compared with physical scans, resolution (MTF50) and noise texture (NPS centroid) differed by
\V{mtf50clinabs-mean}\% and \V{centroidclinabs-mean}\% on average over 40--140~keV, and 70~keV CT numbers
differed by \V{hypr-mae-70-mean}~HU. At 40~keV, the physical scans were noisier, because they retained \V{nm-perpratio-mean}
times as much spectral noise. Denoising reduced 40~keV noise by
\V{sigmared-40-mean}\% and low-count CT-number error by \V{madred-40-mean}\%. On an XCAT heart, the
chain kept at least \V{hypr-recnfpct-40-min}\% of the coronary lumen contrast of the noise-free reference.

\medskip
\noindent\textbf{Significance:}
This is the first open-source VMI chain that applies to energy-integrating and photon-counting systems and has
been compared with physical scans of each. It gives VITs one image-formation step for every simulated system.


\smallskip
\noindent\textbf{\textit{Abbreviations}}\quad ACNR, anticorrelated noise reduction; CNR, contrast-to-noise ratio; CT, computed tomography; FDK, Feldkamp--Davis--Kress; GPU, graphics processing unit; HU, Hounsfield unit; HYPR-LR, highly constrained backprojection with local reconstruction; MTF, modulation transfer function; NPS, noise power spectrum; ROI, region of interest; VIT, virtual imaging trial; VMI, virtual monoenergetic image.
\end{quote}

\section{Introduction}

Spectral computed tomography (CT) measures X-ray attenuation at two or more energies and uses its energy dependence to
separate it into material components, from which virtual monoenergetic images (VMIs) are
formed~\cite{Alvarez1976,McCollough2015,McCollough2020}. Among other uses, low-energy VMIs increase iodine contrast,
and high-energy VMIs reduce beam-hardening and metal artifacts~\cite{McCollough2020}. Energy-integrating CT acquires the measurements either by
changing the X-ray spectrum, with rapid kV switching, dual source, or split filters, or by separating one spectrum with
layered detectors.
Photon-counting CT sorts the detected photons into two or more energy windows~\cite{McCollough2015,McCollough2020,Flohr2020}.
Spectral CT systems of both kinds can be compared in virtual imaging trials (VITs), in which CT simulators model their
acquisitions on the same computational phantoms and patients~\cite{Abadi2020,Abadi2019TMI,McCabe2025,Black2026}. VITs
draw on libraries of personalized computational patients and are increasingly used in imaging innovation and regulatory
science~\cite{Abadi2024,Samei2025}. One VIT reproduced a clinical screening trial in
silico~\cite{Dahal2025,Tushar2025}, with lesion detection by an artificial intelligence model as an
endpoint~\cite{Tushar2025}. Because such endpoints are measured on the images, the formation of the VMIs sets the input
of every analysis that follows.

Forming a VMI requires more than material decomposition. Decomposition amplifies the noise of the measurements, and
its two basis images have strongly anticorrelated noise~\cite{Kalender1988}, here called spectral noise. Spectral noise is
smallest in the VMI of minimum noise and dominates the VMIs far from that energy. The decomposition of each ray is also
nonlinear, so at low counts, as in thin slices, its estimates carry a systematic error as well as noise, here called the
low-count error. Manufacturers therefore follow the decomposition
with their own noise reduction and reconstruction, as in the frequency-split VMIs of one dual-source
system~\cite{Grant2014}. The noise magnitude~\cite{Sellerer2018,Greffier2024}, resolution, and noise
texture~\cite{Greffier2024} of the resulting VMIs differ between systems, and the processing is proprietary, so it
cannot be easily applied to simulated measurements.

For VITs of spectral CT, this leaves a gap. Simulators of specific systems have been compared with physical scans in
noise, noise power spectrum (NPS), and modulation transfer function (MTF)~\cite{Abadi2019TMI,McCabe2025}, but the VMIs
of a trial also depend on the processing that follows the simulated measurements. In one previous comparison, for
example, a 70~keV VMI was formed with the manufacturer's software~\cite{McCabe2025}. In another, 70~keV VMIs were
compared in noise and CT numbers only~\cite{Bhattarai2025}. Several published tools and studies form VMIs without the
manufacturer's software. Examples include open-source tools for dual-energy cone-beam CT~\cite{Keeler2024,Keeler2025},
open-source CT simulation and reconstruction toolkits~\cite{Wu2022,Black2026,ClarkBadea2023}, and a simulation study of
spectral acquisition mechanisms~\cite{Faby2015}, which use generic processing. For conventional CT, the resolution and
noise texture of scanners from different manufacturers have been measured and compared~\cite{Solomon2012,Winslow2017}.
For the VMIs of these spectral CT tools, however, resolution and noise texture have not been compared with physical
scans of energy-integrating and photon-counting systems alike.

An open chain that is to form the VMIs of every simulated system also needs noise reduction that works on every system,
at clinical doses and in thin slices. Many methods reduce noise in spectral CT, and each was developed for its own
setting. Projection-domain filters act on the counts before the decomposition. The likelihood-based filters of Lee
et al.~\cite{Lee2023,LeeKim2025}, for example, were developed for photon-counting data. Image-domain methods act after
reconstruction. They use the anticorrelated noise of the basis images~\cite{Kalender1988}, the redundancy between the
energy images~\cite{Leng2011,Leng2015}, or a split of the spatial frequencies~\cite{Grant2014}. Because they follow the
decomposition, they do not by themselves reduce its low-count error. Penalized-likelihood and one-step
methods~\cite{Long2014,Schmidt2017} model the whole acquisition, but they are typically computationally demanding and
need regularization parameters. A learned denoiser~\cite{Gong2020} depends on its training data, which for a VIT would
have to cover every simulated system. Summing adjacent detector rows reduces the low-count error but thickens the slice. Highly
constrained backprojection
(HYPR)~\cite{Mistretta2006} with local reconstruction (HYPR-LR)~\cite{Johnson2008}, developed for the time frames of a
magnetic resonance imaging (MRI) acquisition, needs neither training data nor iteration. It combines all the images of one
object into a low-noise composite and estimates each image as the composite multiplied by the local ratio of that image
to the composite. Applied to the energy-window images of spectral CT, HYPR-LR reduced noise by 36--76\% in simulations,
without loss of resolution or CT-number accuracy in phantom and patient data~\cite{Leng2011}, and it increased the iodine
contrast-to-noise ratio (CNR) of dual-source VMIs~\cite{Leng2015}. Applied to reconstructed images, however, it does not
address the low-count error of the decomposition, and its uniform window weights every neighbor alike, including those across edges.

In this work, we present a platform-independent VMI chain for spectral CT. The same processing, from the measured
counts to the VMIs, forms the VMIs of rapid kV-switching, dual-source, and photon-counting systems, because a scanner
enters only through the spectral response of its measurements, paired ray by ray. Existing VMI processing, in contrast,
is tied to one kind of system, such as one dual-source system~\cite{Grant2014}, photon-counting
data~\cite{Lee2023,LeeKim2025}, or dual-energy cone-beam CT~\cite{Keeler2024,Keeler2025}. To make one chain work at the
noise of clinical doses, we generalize HYPR-LR so that it can be used at both ends of that chain:
in the projection domain, before material decomposition, and in the image domain, after reconstruction
(\xref{Fig.}{fig:chain}). The generalization keeps the low-noise composite and the local ratio. It chooses the
composite and the averaging weights of each step from the statistics of its own data, so that no smoothing strength is
tuned for a system or an acquisition. Before the decomposition of Black et al.~\cite{BlackBasisVMI}, the composite is the
total count of each ray, so only the share of that count in each measurement is averaged, which reduces the low-count error of the
decomposition. After reconstruction, the composite is the minimum-noise VMI, and the averaging removes
most of the spectral noise. In both steps, the averaging is reduced at edges that the composite shows above its noise,
and neither step combines detector rows or slices. The only setting that differs between systems is a pair of
reconstruction windows. Like a manufacturer's reconstruction kernel, this pair helps set the resolution and noise texture of
the VMIs, and it is chosen so that they approximate a physical scan of that system.

\begin{figure}[!htbp]
\centering
\includegraphics[width=\textwidth]{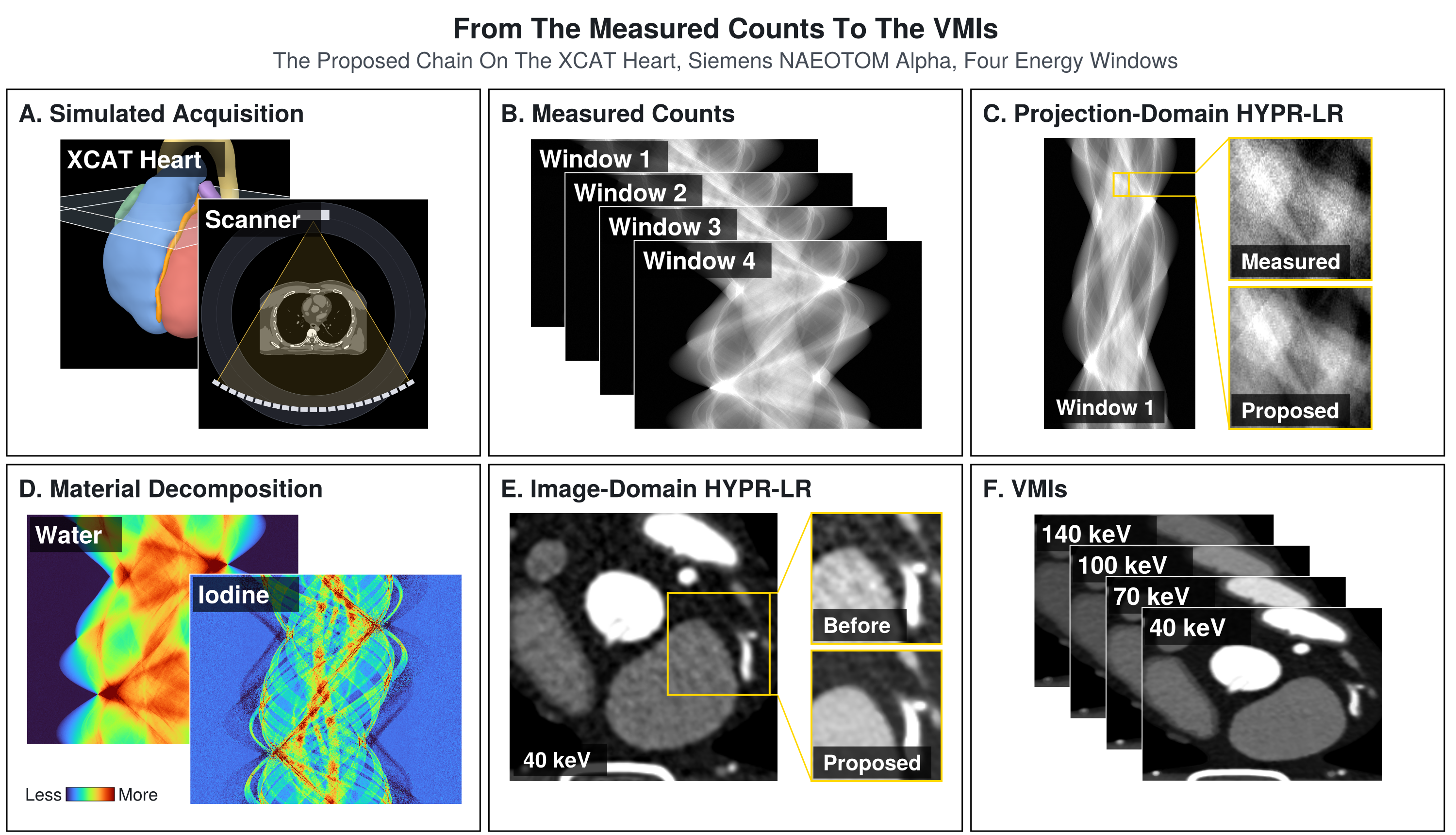}
\caption{The proposed chain from the measured counts to the VMIs, on the XCAT heart and the photon-counting system
(Siemens NAEOTOM Alpha, four energy windows), first realization. \textbf{A.} The XCAT heart in three dimensions from the left anterior oblique, with the aorta,
the coronary arteries, and the simulated 1~cm section (outlined), and that section in a schematic of the scanner (not to
scale), with the X-ray tube, the fan beam, and the detector. \textbf{B.} The sinograms of the four energy windows for one detector row. \textbf{C.} The
sinogram of the first, lowest-energy window, with a region (gold) shown enlarged as measured and after the
projection-domain step. \textbf{D.} The water and iodine basis sinograms after the projection-domain step. \textbf{E.} The
40~keV VMI after reconstruction and anticorrelated noise reduction, in an 80~mm region around the heart, with a region (gold) on the edge of the
blood pool shown enlarged before and after the image-domain step. \textbf{F.} The VMIs of the proposed chain at 40, 70,
100, and 140~keV in the same 80~mm region. The windows are $[-300,1200]$~HU at 40~keV, $[-350,550]$~HU for the
enlargements in E, and $[-160,600]$~HU at the other energies.}
\label{fig:chain}
\end{figure}

The proposed chain is built into the open-source CT simulator \texttt{BasisSimulator.jl}~\cite{Black2026}, so that one
program runs a VIT from the simulated acquisition to the VMIs of every system. The decomposition and the simulated
systems are those of Black et al.~\cite{BlackBasisVMI}, and this work adds the steps that turn that decomposition into a
complete VMI chain. The chain is evaluated on simulated scans of three clinical systems: rapid kV switching (GE
Revolution Apex Elite), dual source (Siemens SOMATOM Definition Flash), and photon counting (Siemens NAEOTOM Alpha), at
the dose of the physical scans. Its VMIs of a Gammex 472 phantom are compared with physical scans of the same phantom on
the same three systems. To show where the simulated and physical VMIs differ, the noise of each VMI is described by two
parts, the noise of the minimum-noise VMI and the spectral noise. The VMIs of the Gammex 472 phantom and
a tissue-characterization phantom are also compared with noise-free references of each system, to measure how much the
denoising reduces noise and CT-number error. Finally, the VMIs of an XCAT heart are compared with a ground truth
calculated from NIST XCOM attenuation coefficients, as in a VIT.

\section{Methodology}
\label{sec:methods}

\subsection{Expected counts and their noise}
\label{sec:forward_model}
\label{sec:likelihood}

The expected counts and their noise follow Black et al.~\cite{BlackBasisVMI}. Attenuation is represented using two basis materials, iodine and water, with mass attenuation coefficients $f_1(E)$ and $f_2(E)$. For ray $i$, let $A_i$ and $C_i$ denote the corresponding basis line integrals. For $K\geq 2$ spectral measurements, the expected value of measurement $k$ is

\begin{equation}
\lambda_{ik}(A_i,C_i)
=
\sum_{e=1}^{N_E}
q_{ike}
\exp\!\left[-f_{1e}A_i-f_{2e}C_i\right],
\label{eq:discrete_forward}
\end{equation}

where $e = 1,\ldots,N_E$ indexes the $N_E$ discrete photon energy samples $E_e$, $f_{1e}=f_1(E_e)$ and $f_{2e}=f_2(E_e)$ are the basis mass attenuation coefficients at $E_e$, and $q_{ike}$ is the expected unattenuated contribution from energy sample $e$. It includes the source spectrum, filtration, bowtie filter, exposure, and detector response. Thus, the acquisition system enters the forward model through $q_{ike}$.

The energy windows of a photon-counting detector divide the photons from a single exposure into separate measurements. In contrast, rapid kV switching and dual-source CT acquire measurements using separate exposures of the same ray.

For the denoising and decomposition steps, the measurements are treated as approximately independent Poisson variables:

\begin{equation}
Y_{ik}\sim\operatorname{Poisson}(\lambda_{ik}).
\label{eq:poisson_model}
\end{equation}

This is an approximation to the noise statistics of practical CT measurements. It provides a common and convenient model for the different acquisition systems considered here.

The corrected measurements are not exactly Poisson~\cite{Whiting2006}, and their variance is modeled as

\begin{equation}
\operatorname{Var}[Y_{ik}]=D_k\left(\lambda_{ik}+s_k^2\right),
\label{eq:variance_model}
\end{equation}

where the dispersion $D_k$ is the variance of measurement $k$ divided by its mean, measured on the unattenuated air rays of the acquisition. For a Poisson count, $D_k=1$. The term $s_k^2$ is the variance, in counts, that the subtracted scatter estimate and the electronic noise add to each measurement. The proposed chain divides each measurement by $D_k$, so that it has the variance of a Poisson count. These Poisson-equivalent counts are $y_{ik}/D_k$.

Define the total measurement and the expected fraction in spectral measurement $k$ as

\begin{equation}
T_i=\sum_{k=1}^{K}Y_{ik},
\qquad
p_{ik}=
\frac{\lambda_{ik}}{\sum_{l=1}^{K}\lambda_{il}}.
\label{eq:total_and_split}
\end{equation}

The total $T_i$ describes the overall transmitted signal, whereas $p_{ik}$ describes how that signal is distributed across the spectral measurements. For independent Poisson measurements, conditioning on their sum gives a multinomial distribution. In particular,

\begin{equation}
\mathbb{E}[Y_{ik}\mid T_i]=T_i p_{ik}.
\label{eq:conditional}
\end{equation}

This relationship is exact under the independent Poisson model and is used here as an approximation for practical CT measurements.

\subsection{HYPR-LR}
\label{sec:hypr}

HYPR was introduced by Mistretta et al.~\cite{Mistretta2006} for time-resolved MRI, to combine a low-noise composite image with the information specific to each image of a series. In HYPR-LR~\cite{Johnson2008}, each image is estimated using the ratio of its locally averaged value to the locally averaged composite.

Consider $K$ measurements or images, $x_1,\ldots,x_K$, and define their composite as

\begin{equation}
x_c=\sum_{k=1}^{K}w_kx_k,
\qquad
\sum_{k=1}^{K}w_k=1.
\label{eq:composite}
\end{equation}

The HYPR-LR estimate of image $k$ is

\begin{equation}
\hat{x}_k
=
x_c
\frac{\mathcal{L}[x_k]}{\mathcal{L}[x_c]},
\label{eq:hypr_lr}
\end{equation}

where $\mathcal{L}$ is a low-pass operator applied identically to every image and to the composite. The composite retains the overall structure, while the local ratio restores the relative information specific to each image.

Leng et al.~\cite{Leng2011} applied HYPR-LR to spectral CT by using the energy-window images as the images to denoise, their mean as the composite, and a $7\times7$ uniform averaging kernel.

The operation is particularly effective when the images share similar spatial structure. For example, suppose that

\begin{equation}
x_k(\mathbf r)=a_k(\mathbf r)x_c(\mathbf r),
\label{eq:hypr_proportional}
\end{equation}

where $a_k$ varies slowly over the image. If $a_k$ is approximately constant within the support of $\mathcal{L}$, then

\begin{equation}
\mathcal{L}[x_k]
\approx
a_k\mathcal{L}[x_c],
\end{equation}

and the HYPR-LR estimate approaches the original image:

\begin{equation}
\hat{x}_k\approx x_k.
\end{equation}

Thus, the composite supplies the common spatial structure, while the local ratio preserves the differences between images.

Three properties are useful for the proposed chain. First, for a fixed composite and a fixed linear operator, the HYPR-LR estimate is linear in the image being processed. Second, the weighted composite is preserved, provided that the same operator is used for every image:

\begin{equation}
\sum_{k=1}^{K}w_k\hat{x}_k=x_c.
\label{eq:composite_preservation}
\end{equation}

Third, because the operation is linear in each image when the composite is fixed, it commutes with linear combinations of the images. This property is useful when generating virtual monoenergetic images (VMIs) from material images.

The ratio in Eq.~\eqref{eq:hypr_lr} requires a nonzero smoothed composite. This can be problematic in regions where the composite approaches zero, such as air and lung. The image-domain method described below therefore uses an additive form that avoids division by the composite.

In the proposed chain, the HYPR principle is applied in the projection and image domains. In both cases, the local averaging weights are calculated from the composite rather than from the individual spectral measurements. This allows the weights to follow structures visible in the composite without requiring a separate scale parameter for each spectral measurement.

\subsection{Projection-domain HYPR-LR and material decomposition}
\label{sec:projection}
\label{sec:decomposition}

In the projection domain, the $K$ measurements of each ray take the place of the images, and their sum is used as the composite:

\begin{equation}
T_i=\sum_{k=1}^{K}y_{ik}.
\label{eq:projection_composite}
\end{equation}

Here, $y_{ik}$ denotes the measured value of spectral measurement $k$ for ray $i$. The projection-domain HYPR operation estimates the local spectral fractions and uses the original total measurement to preserve the total signal.

For ray $i$, the estimated spectral fraction is

\begin{equation}
\hat{p}_{ik}
=
\frac{\displaystyle\sum_{j\in\mathcal N_i}w_{ij}y_{jk}}
{\displaystyle\sum_{j\in\mathcal N_i}w_{ij}T_j},
\label{eq:hypr_split}
\end{equation}

and the denoised measurement is

\begin{equation}
\hat{y}_{ik}=T_i\hat{p}_{ik}.
\label{eq:hypr_counts}
\end{equation}

Here, $\mathcal N_i$ denotes a $3\times3$ neighborhood of detector columns and views within the same detector row. The proposed chain fits a plane rather than a constant: $\hat p_{ik}$ is the intercept of the weighted least-squares fit of $y_{jk}/T_j$ on the column and view offsets, with weights $w_{ij}T_j$, and its estimated fractions also sum to one. Only views of the same parity are pooled, so that odd- and even-numbered views remain separate half-acquisitions.

The weights are calculated from the total measurements:

\begin{equation}
w_{ij}
=
\exp\!\left[
-\frac{(T_i-T_j)^2}{2(T_i+T_j)}
\right].
\label{eq:projection_weights}
\end{equation}

For independent Poisson measurements, the variance of the difference between two total measurements is approximately $T_i+T_j$. The weight therefore gives greater importance to neighboring rays whose total measurements are similar relative to their expected noise. It acts as a noise-normalized similarity measure and reduces averaging across edges visible in the total-count projection.

The estimated fractions sum to one:

\begin{equation}
\sum_{k=1}^{K}\hat{p}_{ik}=1.
\end{equation}

Consequently, the denoised measurements preserve the original total:

\begin{equation}
\sum_{k=1}^{K}\hat{y}_{ik}=T_i.
\label{eq:total_preservation}
\end{equation}

This is an important feature of the projection-domain operation: it reduces noise in the spectral distribution while leaving the total measurement of each ray unchanged.

If the expected spectral fractions are approximately constant within the neighborhood, Eq.~\eqref{eq:conditional} implies that the pooled estimate is approximately correct on average. The neighborhood is kept relatively small to limit the averaging of spectral differences across small structures. In particular, a wider neighborhood could spread the spectral signature of small iodinated structures, such as a 3~mm vessel, when their total signal differs only slightly from that of the surrounding tissue. Detector rows are never combined.

The resulting $\hat y_{ik}$ values are denoised measurements. Because neighboring rays contribute to each estimate, these values are spatially correlated and should be regarded as processed measurements rather than independent Poisson observations.

Material decomposition follows Black et al.~\cite{BlackBasisVMI}. For each ray, the iodine and water line integrals are estimated by minimizing the Poisson-form objective

\begin{equation}
(\hat A_i,\hat C_i)
=
\underset{A_i,C_i}{\operatorname{argmin}}
\sum_{k=1}^{K}
\left[
\lambda_{ik}(A_i,C_i)
-
\hat y_{ik}\log\lambda_{ik}(A_i,C_i)
\right],
\label{eq:decomposition_objective}
\end{equation}

subject to the prescribed parameter bounds.

Since the measurements entering this objective have already been denoised, the objective is used as a working Poisson criterion. It is not an exact likelihood for the correlated processed measurements. For two measurements and two basis materials, the solution can reproduce both input measurements wherever the solution lies within the parameter bounds and the forward model permits an exact fit. For more than two measurements, the objective provides a consistent fitting criterion when the forward model correctly describes the expected measurements.

\subsection{Reconstruction of the uncorrelated pair and ACNR}
\label{sec:pair}
\label{sec:acnr}

The basis sinograms are reconstructed with Feldkamp--Davis--Kress (FDK) filtered backprojection~\cite{Feldkamp1984}, at the slice thickness, field of view, and matrix of the corresponding clinical series. With $a$ and $c$ the reconstructed iodine and water density images, the VMI at energy $E_0$ is

\begin{equation}
\mu_{\mathrm{VMI}}(E_0)
=
f_1(E_0)a+f_2(E_0)c.
\label{eq:vmi_generation}
\end{equation}

The noise of $a$ and $c$ is strongly anticorrelated~\cite{Kalender1988}, and it cancels in the VMI only where the two images have the same resolution and noise texture. The two images are therefore reconstructed as a pair with uncorrelated noise. The first is the minimum-noise VMI $M$, at the energy $E^\star$ of lowest CT-number noise, searched over 40--140~keV in 1~keV steps. The second is the complementary image, the iodine image without its component that is linearly related to $M$:

\begin{equation}
I_\perp=a-\beta M,
\qquad
\beta
=
\frac{\operatorname{Cov}_{n}(a,M)}
{\operatorname{Var}_{n}(M)},
\label{eq:beta}
\end{equation}

where $\operatorname{Cov}_{n}$ and $\operatorname{Var}_{n}$ are the covariance and variance of the noise, estimated from half the difference of the reconstructions from the odd- and even-numbered views. Because $a=\beta M+I_\perp$ and $M$ is the VMI at $E^\star$, every VMI is a linear combination of the pair:

\begin{equation}
\mu_{\mathrm{VMI}}(E_0)
=
\mathcal A(E_0)M+\mathcal B(E_0)I_\perp,
\label{eq:vmi_pair}
\end{equation}

with

\begin{equation}
\mathcal A(E_0)
=
\beta f_1(E_0)
+
\frac{f_2(E_0)}{f_2(E^\star)}
\left[1-\beta f_1(E^\star)\right],
\qquad
\mathcal B(E_0)
=
f_1(E_0)
-
\frac{f_2(E_0)f_1(E^\star)}
{f_2(E^\star)}.
\label{eq:vmi_A}
\end{equation}

At $E^\star$, $\mathcal A=1$ and $\mathcal B=0$. The minimum-noise VMI is therefore $M$ itself, and $I_\perp$ carries the change of the VMIs away from that energy. The energy $E^\star$ and the coefficient $\beta$ are measured once for each system and phantom, on an acquisition without denoising, and are then held fixed across realizations and processing arms.

Each image of the pair is reconstructed with its own smooth apodization of the ramp filter,

\begin{equation}
W(\nu)=\exp\!\left[-\left(\frac{\nu}{\nu_c}\right)^n\right],
\label{eq:apodization}
\end{equation}

where $\nu$ is a fraction of the Nyquist frequency of the image grid. The window $W_M$ shapes the resolution and noise texture of the minimum-noise VMI, and $W_\perp$ shapes how they change with $\mathcal B(E_0)$. This window pair is the only reconstruction setting chosen separately for each system.

Anticorrelated noise reduction (ACNR)~\cite{Kalender1988} is then applied to the complementary image only, so the minimum-noise VMI is unchanged. It uses a Gaussian high-pass filter with a width of 1.5 pixels, $9\times9$ local regressions, and four passes, with the regression coefficients clamped between zero and minus the smaller of 20 and the global noise ratio. Because ACNR changes $I_\perp$ after $\beta$ is estimated, the noise covariance of the pair after ACNR is measured on the images rather than assumed to be zero.

\subsection{Image-domain HYPR-LR}
\label{sec:image}

The image-domain operation uses the minimum-noise VMI $M$ as its composite and the complementary image $I_\perp$ as the component to be denoised. Since every VMI is a linear combination of these two images, processing the pair is sufficient to generate the denoised VMI series.

The conventional ratio form of HYPR-LR can become unstable where the composite approaches zero, such as in air and lung. Instead, the complementary image is locally averaged using weights determined by the minimum-noise VMI:

\begin{equation}
\tilde I_{\perp,i}
=
\frac{
\displaystyle\sum_{j\in\mathcal N_i}w_{ij}I_{\perp,j}
}{
\displaystyle\sum_{j\in\mathcal N_i}w_{ij}
},
\label{eq:image_pool}
\end{equation}

with

\begin{equation}
w_{ij}
=
\exp\!\left[
-\frac{(M_i-M_j)^2}{2(v_i+v_j)}
\right],
\label{eq:image_weights}
\end{equation}

where $v_i$ and $v_j$ are the estimated noise variances of the minimum-noise VMI at voxels $i$ and $j$. The weights give greater importance to voxels with similar composite values relative to their estimated noise.

Equation~\eqref{eq:image_weights} uses $v_i+v_j$ as the variance of the difference between two voxel values. This is exact when their noise is independent and is an approximation when reconstructed voxel noise is spatially correlated. The variance estimates are obtained from half the difference between the odd- and even-view reconstructions, using a $15\times15$ neighborhood to account for spatial variation in noise.

The denoised complementary image is combined with the unchanged composite:

\begin{equation}
\tilde a=\beta M+\tilde I_\perp,
\label{eq:denoised_a}
\end{equation}

and

\begin{equation}
\tilde c
=
\frac{M-f_1(E^\star)\tilde a}
{f_2(E^\star)}.
\label{eq:denoised_c}
\end{equation}

The resulting VMI at energy $E_0$ is

\begin{equation}
\tilde\mu_{\mathrm{VMI}}(E_0)
=
f_1(E_0)\tilde a+f_2(E_0)\tilde c.
\label{eq:denoised_vmi}
\end{equation}

Equivalently,

\begin{equation}
\tilde\mu_{\mathrm{VMI}}(E_0)
=
\mathcal A(E_0)M+
\mathcal B(E_0)\tilde I_\perp.
\label{eq:denoised_vmi_pair}
\end{equation}

This is an additive, composite-guided form of HYPR-LR. It preserves the minimum-noise VMI and smooths only the complementary component. It agrees with the conventional ratio form when $M$ is approximately constant over the local averaging neighborhood. More generally, it should be regarded as an additive extension rather than an identical implementation of the conventional ratio equation.

The weights depend only on $M$. Consequently, the operation uses structures visible in the minimum-noise VMI to guide the denoising of the complementary image. Structures that are weak or absent in $M$ may not be fully preserved in the complementary image. This limitation is particularly relevant to small or faint iodinated structures and is examined using the XCAT heart.

The neighborhood width is selected separately for each acquisition from 3, 5, 7, 11, 15, 21, 31, and 41 voxels. Selection is based on the odd- and even-view half-acquisitions. For each candidate width, the complementary image from one half is smoothed and compared with the unsmoothed complementary image from the other half. The smoothed noise of their difference is subtracted from the squared difference. This provides an estimate of the mean squared error of the smoothing, its systematic error squared plus its variance, up to a constant, and the width with the smallest value is selected.

The same procedure is applied within each image slice. Adjacent slices are never combined.

\subsection{Noise of a VMI as a function of energy}
\label{sec:noise_model}

When all VMIs are generated from the same pair of images using the same spatial processing, their noise can be described using the covariance of that pair. Let $\sigma_M$ and $\sigma_\perp$ denote the noise standard deviations of $M$ and $I_\perp$, respectively, and let $\rho$ denote their noise correlation coefficient.

From Eq.~\eqref{eq:vmi_pair}, the CT-number noise standard deviation at energy $E$ is

\begin{equation}
\sigma_{\mathrm{HU}}(E)
=
\frac{1000}{\mu_{\mathrm w}(E)}
\sqrt{
\mathcal A(E)^2\sigma_M^2
+
\mathcal B(E)^2\sigma_\perp^2
+
2\mathcal A(E)\mathcal B(E)
\rho\sigma_M\sigma_\perp
},
\label{eq:noise_energy}
\end{equation}

where $\mu_{\mathrm w}(E)$ is the linear attenuation coefficient of water.

This expression separates the noise contributions from the minimum-noise VMI and the complementary image. The first contribution is determined primarily by the total measurements and the reconstruction window $W_M$. The second describes the spectral noise remaining in the complementary image after decomposition, reconstruction, and denoising. Its contribution changes with energy through $\mathcal B(E)$.

The model can be fitted using noise measurements at three or more energies, provided that the energy-dependent coefficients provide sufficient variation to identify the parameters. The fitted parameters are $\sigma_M$, $\sigma_\perp$, and $\rho$, with constraints $\sigma_M,\sigma_\perp\geq0$ and $|\rho|\leq1$.

The model is fitted by least squares in $\log\sigma_{\mathrm{HU}}$. It is evaluated using the noise of every building block at 11 energies and the noise of every physical scan at 40, 70, 100, and 140~keV. For physical systems, the decomposition pair is not directly available. The fitted model therefore provides a test of whether the measured VMI noise follows the proposed two-image representation.

\subsection{Experiments}
\label{sec:experiments}

The evaluation has five parts, reported in the same order in the Results. (1) The VMIs of the proposed chain were
compared with the noise-free reference of the same system on the Gammex 472 and tissue-characterization phantoms, to
measure the reduction of noise and CT-number error. (2) The steps of the proposed chain were applied alone and in combination, to
show what each contributes. (3) The VMIs were compared with physical scans of the Gammex 472 phantom on the three
clinical scanners. (4) The noise model and the decomposition were checked on the simulated measurements. (5) On the XCAT heart, the VMIs
were compared with a calculated ground truth and with the noise-free reference, as in a VIT.

\subsubsection{Simulated acquisitions and phantoms}
\label{sec:eval_setup}

Three clinical systems were simulated with \texttt{BasisSimulator.jl} version 0.16.6~\cite{Black2026}, with the
geometry, spectra, and detector models of Black et al.~\cite{BlackBasisVMI} (\xref{Table}{tab:acquisitions}). They are
the Revolution Apex Elite (GE HealthCare, Waukesha, WI, USA) with rapid kV switching, the SOMATOM Definition Flash
(Siemens Healthineers, Forchheim, Germany) with dual source, and the NAEOTOM Alpha (Siemens Healthineers) with four
energy windows. Tube potential, filtration, and rotation time were set to those of the physical scans, and the tube
current was set so that the volume CT dose index (CTDI$_{\mathrm{vol}}$) equaled that of the physical scans. Detector
responses and patient scatter came from lookup tables computed with Geant4 Monte Carlo
simulations~\cite{Agostinelli2003,Allison2016} of each scanner, and each system subtracted its own estimate of the
scatter. The focal spot was modeled for every system. The energy-integrating detectors included the energy-weighted
noise of the detected X-rays and an electronic noise of 1500 electrons, the same for both systems. The photon-counting
detector included charge sharing between neighboring pixels and pile-up. As in a real detector, its pixels differed slightly in
gain, the signal produced per keV of deposited energy, and in the energies of their thresholds. Its pile-up and flat field were corrected from simulated calibration scans of air
and water, as on a clinical scanner.

\begin{table}[!htbp]
\centering
\caption{Acquisition parameters of the simulated spectral CT configurations. Tube potential, filtration, rotation time, and CTDI$_{\mathrm{vol}}$ are those of the physical Gammex 472 scans. Each simulation is reconstructed on the slice
thickness and field of view of the clinical VMI series with which it is compared. The reconstruction windows are
$W(\nu)=\exp[-(\nu/\nu_c)^n]$, with $\nu$ as a fraction of the image-grid Nyquist frequency, chosen as described in \xref{Section}{sec:calibration}. $E^\star$ is the energy of the composite. Energy thresholds apply only to the NAEOTOM Alpha (---). UFC denotes the
UltraFast Ceramic scintillator, GSI Gemstone Spectral Imaging, and QIR quantum iterative reconstruction.}
\label{tab:acquisitions}
\small
\setlength{\tabcolsep}{4pt}
\begin{tabular}{lccc}
\toprule
 & \multicolumn{2}{c}{Energy-integrating} & Photon-counting\\
\cmidrule(lr){2-3}\cmidrule(lr){4-4}
& GE Revolution & Siemens SOMATOM & Siemens NAEOTOM\\
Parameter & Apex Elite & Definition Flash & Alpha\\
 & (rapid kV switching, $K=2$) & (dual source, $K=2$) & (photon counting, $K=4$)\\
\midrule
Detector material        & Gemstone     & Gd$_2$O$_2$S (UFC) & CdTe\\
Source-to-isocenter (mm) & 625.6        & 595.0         & 610.0\\
Source-to-detector (mm)  & 1100.0       & 1085.6        & 1113.0\\
Detector pitch at isocenter (mm) & $0.600\times0.625$ & $0.705\times0.600$ & $0.373\times0.399$\\
Electronic noise         & 1500 e$^{-}$ & 1500 e$^{-}$ & 1.9 keV\\
Focal spot (mm)          & $1.0\times1.0$ & $0.7\times0.7$ & $0.4\times0.5$\\
Tube potential (kV)     & 80 / 140     & 80 / Sn140    & 140\\
Duty cycle               & 0.65 / 0.35  & 1.0 / 1.0     & 1.0\\
Gantry rotation time (s) & 0.5          & 0.5           & 0.5\\
Views per rotation       & 984 per potential  & 1152 per tube & 1200\\
Samples per view (gantry motion) & 5            & 5             & 5\\
Permanent filtration     & Al 2.5\,mm   & Al 8.4\,mm    & Al 3.0\,mm\\
Added filtration         & Al 4.5\,mm   & Sn 0.4\,mm (tube B) & Ti 0.9\,mm\\
Energy thresholds (keV)  & ---          & ---           & 20, 35, 55, 70\\
CTDI$_{\mathrm{vol}}$ (mGy) & \V{ge-dose-ctdi} & \V{flash-dose-ctdi} & \V{alpha-dose-ctdi}\\
\midrule
\multicolumn{4}{l}{\textit{Reconstruction}}\\
Slice thickness (mm)     & 0.625        & 1.0           & 0.4\\
Field of view (mm), matrix & 350, $512^2$ & 330, $512^2$ & 350, $512^2$\\
Clinical VMI kernel      & STANDARD (GSI) & D40f & Br36f, QIR off\\
Composite window $(\nu_c,n)$ & (\V{ge-composite-fc}, \V{ge-composite-p}) & (\V{flash-composite-fc}, \V{flash-composite-p}) & (\V{alpha-composite-fc}, \V{alpha-composite-p})\\
Complement window $(\nu_c,n)$ & (\V{ge-complement-fc}, \V{ge-complement-p}) & (\V{flash-complement-fc}, \V{flash-complement-p}) & (\V{alpha-complement-fc}, \V{alpha-complement-p})\\
Composite energy $E^\star$ (keV) & \V{ge-composite-E} & \V{flash-composite-E} & \V{alpha-composite-E}\\
\bottomrule
\end{tabular}
\end{table}
Three phantoms were used (\xref{Fig.}{fig:phantoms}). The Gammex 472 phantom (Gammex Inc., Middleton, WI,
USA)~\cite{Gammex472} was used in the insert arrangement of the physical scans, with iodine (2--20~mg/mL), calcium
(50--400~mg/mL), and two pure-water inserts. The tissue-characterization phantom of Black et al.~\cite{BlackBasisVMI}
spans lung to cortical bone. The third phantom was a 1~cm section of the XCAT adult male chest~\cite{Segars2010} with
coronary plaque, at 0.2~mm, in the arterial phase. The XCAT section contains iodinated coronary arteries (15.5~mg/mL) a few
millimeters across and calcified, lipid, and fibrous plaque on the left anterior descending artery. It was
reconstructed on a 200~mm cardiac field of view at the native slice thickness of each system, with the Gammex windows
applied as the same functions of physical frequency. The other phantoms were reconstructed at the slice thickness and
field of view of the clinical series. Every acquisition was simulated once without quantum or electronic noise, for the noise-free
reference, and three times with noise, with independent random seeds. The Gammex 472 phantom had a fourth noisy
realization, used only to choose the reconstruction filters.

\begin{figure}[!htbp]
\centering
\includegraphics[width=\textwidth]{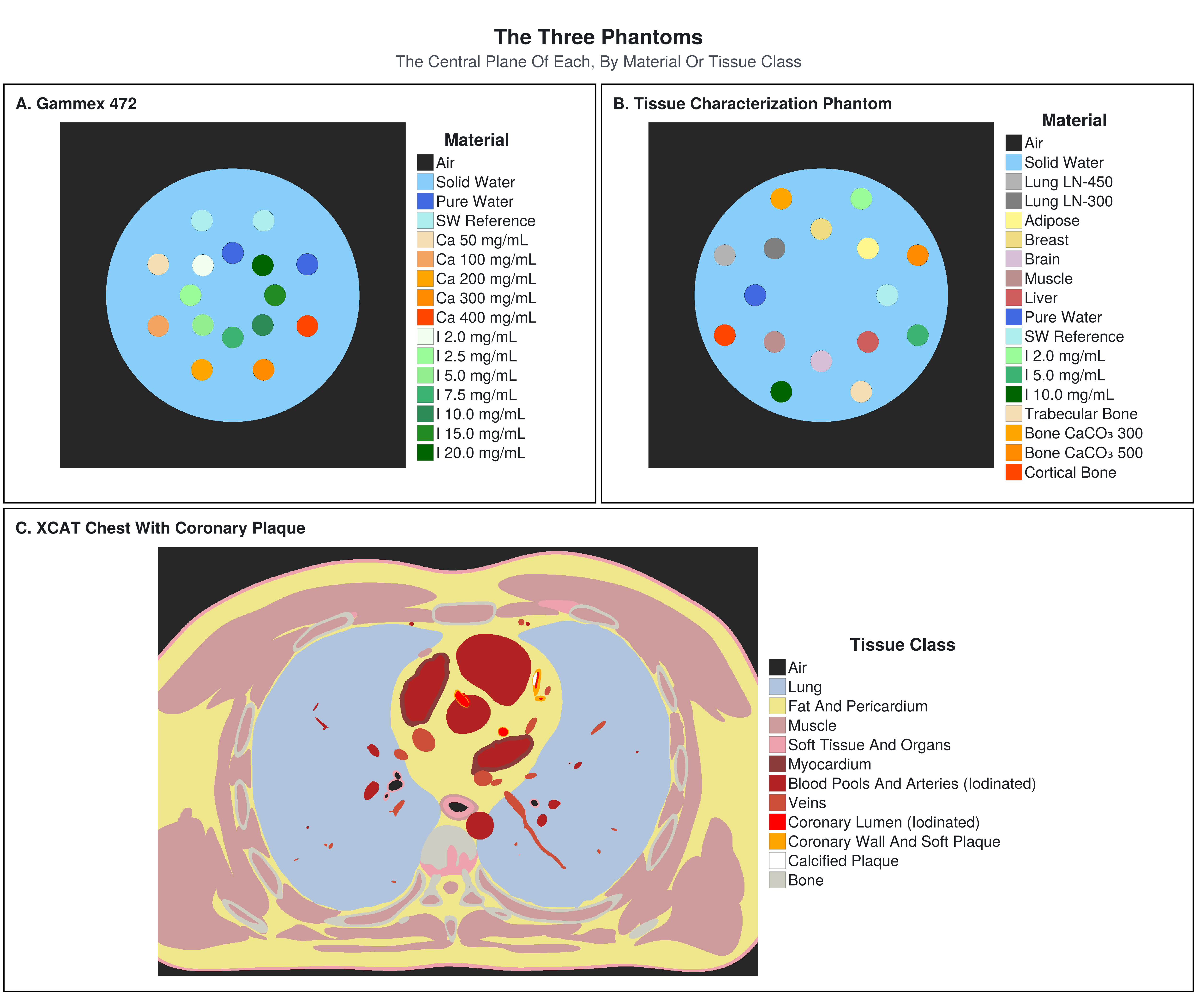}
\caption{The simulated phantoms, colored by material or tissue class. \textbf{A.} The Gammex 472 phantom.
\textbf{B.} The tissue-characterization phantom. \textbf{C.} The XCAT chest at the center of its section, by tissue
class.}
\label{fig:phantoms}
\end{figure}
\subsubsection{Reconstruction windows}
\label{sec:calibration}

Besides the detector, focal spot, and geometry of each system, the resolution and noise texture of the VMIs are shaped
mainly by the pair of reconstruction windows (\xeq{eq:apodization}), one for the minimum-noise VMI and one for the
complementary image. For each system,
the pair was chosen from a grid of filter shapes so that the MTF and the shape of the NPS of its VMIs approximated those
of the physical Gammex 472 scan at 40, 70, 100, and 140~keV. The choice used only the fourth noisy realization. The
noise magnitude, the CT numbers, and every result on the other phantoms were not used in the choice, and all results
are reported on the other realizations.

\subsubsection{Evaluation}
\label{sec:eval_benchmark}
\label{sec:metrics}

The noise-free reference of each system is the same acquisition simulated without quantum or electronic noise. It was
decomposed and reconstructed with the same windows as the noisy acquisitions, and it needs no denoising because it
contains no noise. It therefore shows what the scanner itself resolves, and differences from it measure the effect of
noise and denoising. For the photon-counting system, the reference used an ideal copy of the detector, in which every
pixel had the same gain and the same thresholds. Two processing arms were compared with it: the proposed chain and
the same chain without its two denoising steps, which shares its decomposition and reconstruction. The physical VMIs
come from each manufacturer's own decomposition and processing, so the comparison with them is a benchmark at the same
dose and similar resolution, not a comparison of methods on the same measurements.

A separate analysis showed what each step of the proposed chain contributes. On the first Gammex 472 realization only,
the steps were applied alone and in combination, as seven building blocks: no denoising, ACNR alone, the
projection-domain step alone and with ACNR, the image-domain step alone, both steps without ACNR, and the proposed
chain. The arm without denoising was also reconstructed with the windows applied to the water and iodine images instead
of the pair.

Noise, NPS, and MTF were measured following AAPM Task Group 233~\cite{Samei2019}, in the same regions on the
simulated and physical VMIs (\xref{Fig.}{fig:rois}). Image noise $\sigma_{\mathrm{HU}}$ is the standard deviation in
eight uniform regions of the phantom body. Resolution is summarized by MTF50 and MTF10, the spatial frequencies at which
the MTF, measured on the edge of the Ca~400~mg/mL insert, falls to 50\% and 10\%. Noise texture is summarized by the
centroid, or mean frequency, of the NPS. The CT-number error is the mean absolute difference of the mean CT numbers of
the 12 calcium and iodine inserts from those of the noise-free reference. CT numbers were compared with the physical scans by the mean absolute difference
over all 16 inserts and by linear regression. The iodine contrast-to-noise ratio (CNR) is the difference between an
insert and the background divided by their noise. On the XCAT heart, the ground truth is the anatomy of the phantom
with CT numbers calculated from NIST XCOM attenuation coefficients~\cite{NISTXCOM}, averaged onto each image grid. The
contrast of the coronary lumen was divided by that of the ground truth, which shows how well the scanner resolves the
artery, and by that of the noise-free reference, which shows how much of that the denoising keeps. Results are means
over the three realizations.

\subsubsection{Checks of the noise model and the decomposition}
\label{sec:eval_statistics}

Four checks tested the assumptions on which the two denoising steps and the decomposition rest. First, both treat each
measurement, divided by its dispersion $D_k$, as a Poisson count (\xeq{eq:variance_model}). To test this, the variance
of every ray over the three noisy Gammex 472 realizations was compared with its expected count, taken from the same
acquisition simulated without noise. The rays were grouped by expected count, and $D_k$ and $s_k$ were fitted to the
variances of the groups by least squares and compared with the dispersion of the air rays. Second, the expected counts
at the decomposed line integrals should reproduce the counts that the decomposition receives. This was tested on
200{,}000 random rays of the first realization, as measured and after the projection-domain step, with the difference
expressed in units of the noise of the counts. Third, the projection-domain step should not change the expected counts
(\xeq{eq:conditional}). This was tested on synthetic rays of known expected counts. Fourth, the image-domain step uses
the noise estimated from the odd- and even-view half-acquisitions. This estimate was compared with the noise between two
independent realizations.

\section{Results}
\label{sec:results}

The results follow the five steps of the evaluation: the comparison with the noise-free reference, the building
blocks of the proposed chain, the comparison with physical scans, the checks of the noise model and the decomposition, and the XCAT heart.

\subsection{Noise and CT-number error}
\label{sec:results_quality}

Compared with the same chain without denoising, the proposed chain reduced the noise of the Gammex 472 VMIs at every
energy (\xref{Table}{tab:gammex}). The reduction was largest at 40~keV, \Vrange{sigmared-40-min}{sigmared-40-max}\% (from
\Vrange{none-sigma-40-min}{none-sigma-40-max} to \Vrange{hypr-sigma-40-min}{hypr-sigma-40-max}~HU), and smallest at
70~keV, near the minimum-noise energy (\Vrange{sigmared-70-min}{sigmared-70-max}\%). At 140~keV, the reduction was
\Vrange{sigmared-140-min}{sigmared-140-max}\%. Relative to the noise-free reference, the MTF50 was
\Vrange{hypr-mtf50ref-40-min}{hypr-mtf50ref-40-max} at 40~keV, \Vrange{hypr-mtf50ref-70-min}{hypr-mtf50ref-70-max} at
70~keV, and \Vrange{hypr-mtf50ref-140-min}{hypr-mtf50ref-140-max} at 140~keV, so the proposed chain largely kept the
resolution set by the reconstruction.

\begin{table}[!htbp]
\centering
\caption{Accuracy, noise, and resolution of the Gammex 472 VMIs against the noise-free reference, mean
over three realizations. The mean absolute difference is taken over the mean CT numbers of the 12 calcium and
iodine inserts at 40~keV, against those of the noise-free reference. $\sigma$ is
the HU standard deviation in the solid-water body. The MTF50 ratio is the MTF50 of the arm relative to that
of the reference.}
\label{tab:gammex}
\footnotesize
\setlength{\tabcolsep}{4pt}
\begin{tabular}{llrrrrrrr}
\toprule
& & \shortstack{Mean absolute\\ difference} & \multicolumn{4}{c}{$\sigma$ (HU)} & \multicolumn{2}{c}{MTF50 ratio}\\
\cmidrule(lr){4-7}\cmidrule(lr){8-9}
Scanner & Arm & at 40 keV (HU) & 40 & 70 & 100 & 140 keV & 40 & 70 keV\\
\midrule
GE & No denoising & 65.7 & 382.7 & 49.0 & 55.5 & 89.0 & 0.97 & 1.00\\
 & \textbf{Proposed} & 6.5 & 36.4 & 26.6 & 24.3 & 23.4 & 0.93 & 0.99\\
& \textit{Noise-free} & & 2.1 & 0.8 & 0.7 & 0.7 & 1.00 & 1.00\\
\midrule
Flash & No denoising & 22.0 & 157.8 & 40.0 & 45.5 & 55.2 & 1.00 & 1.00\\
 & \textbf{Proposed} & 3.3 & 38.9 & 37.1 & 37.1 & 37.1 & 1.09 & 1.00\\
& \textit{Noise-free} & & 1.9 & 1.1 & 1.0 & 0.9 & 1.00 & 1.00\\
\midrule
Alpha & No denoising & 76.9 & 236.6 & 36.6 & 43.3 & 62.1 & 1.00 & 1.00\\
 & \textbf{Proposed} & 13.3 & 39.1 & 28.2 & 25.6 & 24.6 & 0.97 & 0.99\\
& \textit{Noise-free} & & 0.4 & 0.2 & 0.2 & 0.2 & 1.00 & 1.00\\
\bottomrule
\end{tabular}
\end{table}

Without denoising, the 40~keV VMIs carried the low-count error of the per-ray decomposition. The CT numbers of the
calcium and iodine inserts differed from the noise-free reference by \Vrange{none-mad-40-min}{none-mad-40-max}~HU (mean absolute difference).
The proposed chain reduced this difference by \Vrange{madred-40-min}{madred-40-max}\% at 40~keV, to
\Vrange{hypr-mad-40-min}{hypr-mad-40-max}~HU, and by \Vrange{madred-70-min}{madred-70-max}\% at 70~keV. At 100 and
140~keV, where the difference without denoising was small (\V{none-mad-140-min} to \V{none-mad-100-max}~HU), the
proposed chain left \Vrange{hypr-mad-100-min}{hypr-mad-100-max}~HU at 100~keV and
\Vrange{hypr-mad-140-min}{hypr-mad-140-max}~HU at 140~keV, slightly more than without denoising on most systems. The
difference that remained at 40~keV was largest on the Alpha, which
records fewer counts per ray than the other two systems and divides them among four energy windows. On the
tissue-characterization phantom, from lung to cortical bone, the CT numbers of the proposed chain agreed with the noise-free
reference to within \Vrange{hypr-tissueref-min}{hypr-tissueref-max}~HU (mean absolute difference over the inserts and
energies), with the largest differences at 40~keV. The complete chain took \Vrange{time-min}{time-max}~s per
acquisition of 4 to 12 slices on one RTX PRO 6000 Blackwell graphics processing unit (NVIDIA, Santa Clara, CA, USA).

\subsection{Building blocks of the proposed chain}
\label{sec:results_blocks}

\xref{Fig.}{fig:noise_blocks} shows the noise of each building block from 40 to 140~keV, and
\xref{Fig.}{fig:blocks_images} shows the 40~keV images. Without denoising, the noise was highest at 40~keV
(\Vrange{block-none-40-min}{block-none-40-max}~HU), lowest near the minimum-noise energy, and higher again at 140~keV
(\Vrange{block-none-140-min}{block-none-140-max}~HU). ACNR alone and the projection-domain step alone lowered the
40~keV noise, to \Vrange{block-acnr-40-min}{block-acnr-40-max} and \Vrange{block-hypr_proj-40-min}{block-hypr_proj-40-max}~HU,
but neither removed its rise above the minimum-noise energy, except ACNR on the Flash. The image-domain step reduced the
spectral noise at every energy. The proposed chain lowered the 40~keV noise to \Vrange{block-hypr-40-min}{block-hypr-40-max}~HU. The noise of the
proposed chain decreased with energy on the GE and Alpha and was flat above 70~keV on the Flash.

\begin{figure}[!htbp]
\centering
\includegraphics[width=\textwidth]{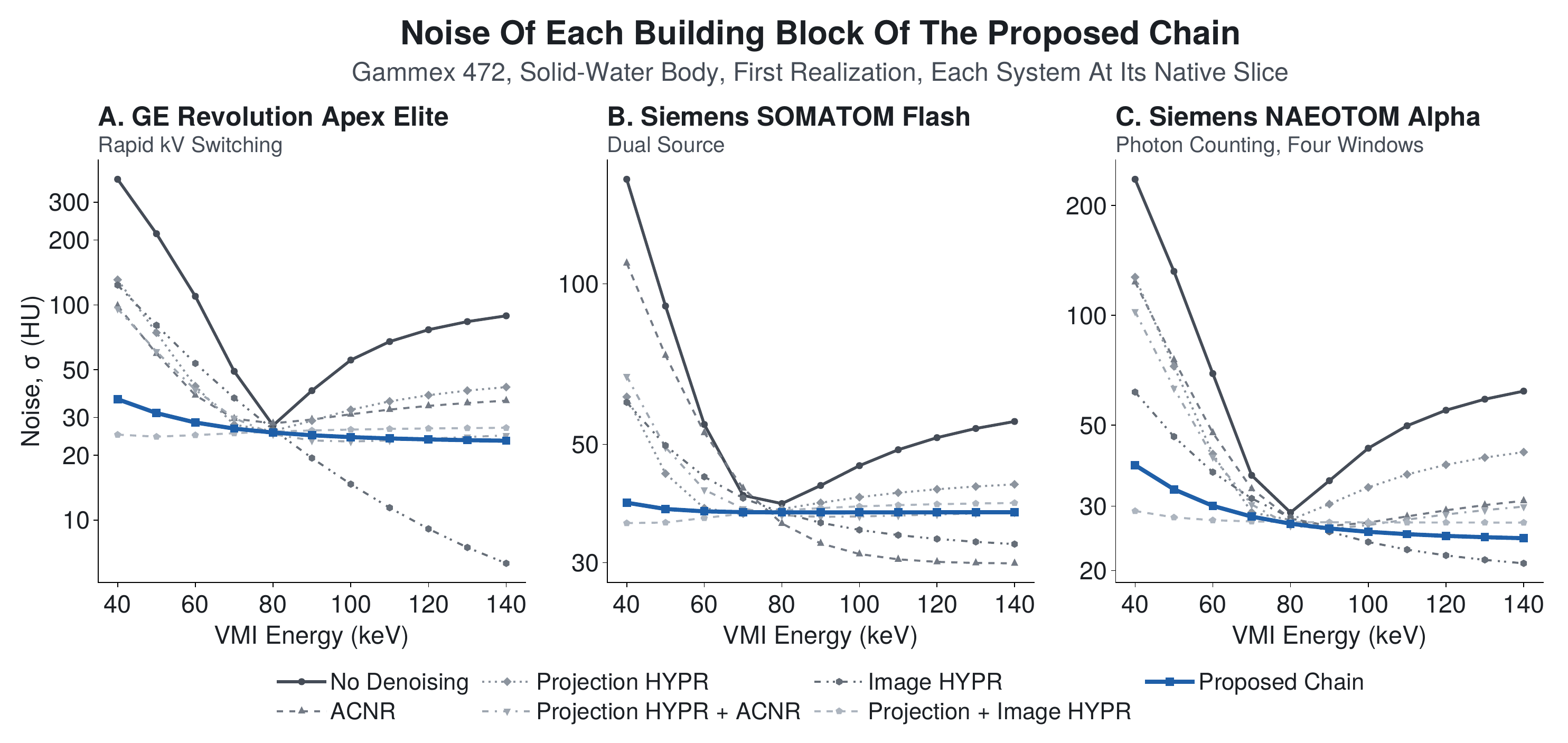}
\caption{Noise of each building block of the proposed chain against VMI energy. Noise is the standard
deviation of the CT number in the solid-water body of the simulated Gammex 472 phantom, first realization, for the
seven building blocks listed in \xref{Section}{sec:eval_benchmark}. \textbf{A.}--\textbf{C.} The three systems. The
proposed chain is drawn in blue and the proposed chain without denoising in dark gray. Every curve shares the
decomposition and the reconstruction. The vertical axis is logarithmic.}
\label{fig:noise_blocks}
\end{figure}
The effect of ACNR differed between the systems. On the GE and Flash, the noise without ACNR rose with energy, and ACNR of
the complementary image removed this rise. On the Alpha, the noise without ACNR was nearly flat, and ACNR lowered it at
140~keV, from \V{alpha-block-hypr_noacnr-140} to \V{alpha-block-hypr-140}~HU. On every system, ACNR raised the 40~keV
noise, from \Vrange{block-hypr_noacnr-40-min}{block-hypr_noacnr-40-max} to \Vrange{block-hypr-40-min}{block-hypr-40-max}~HU.

At 70~keV, no step changed the MTF, and only on the GE did the steps change the NPS (\xref{Fig.}{fig:block_quality}).
There, every step removed the high-frequency tail of the NPS without denoising, and ACNR shifted it below that of the
physical scan. At 140~keV, ACNR
and each HYPR-LR step alone shifted the NPS, and the proposed chain brought it close to that of the physical scan. The 10--90\% width of the
outer edge of the phantom at 40~keV was \V{ge-rim-reference} and \V{alpha-rim-reference}~mm in the noise-free GE and
Alpha references and \V{ge-rim-hypr} and \V{alpha-rim-hypr}~mm after the proposed chain. On the Flash, this edge lies at the
limit of the physical dual-energy field and was not evaluated.

\xref{Fig.}{fig:pair_windows} shows why the windows act on the uncorrelated pair. Applied to the water and iodine
images instead, the same two windows left the anticorrelated noise uncanceled at the frequencies at which they differ.
On the GE and Alpha, windows applied to the water and iodine images raised the 70~keV noise without denoising, by up
to a factor of \V{pw-ratio-max}. On the GE, the noise rose from \V{ge-pw-sigma-pair} to \V{ge-pw-sigma-basis}~HU, and its
NPS centroid moved from \V{ge-pw-cent-pair} to
\V{ge-pw-cent-basis} times that of the physical scan.

\subsection{Comparison with physical scans}
\label{sec:results_clinical}

\xref{Fig.}{fig:clinical_images} and \xref{Table}{tab:clinical} compare the simulated Gammex 472 VMIs with physical
scans of the same phantom. With the chosen windows, the MTF50 of the proposed chain was within \V{mtf50clinpct-min} to
\V{mtf50clinpct-max}\% of the physical scans at every energy (\xref{Fig.}{fig:mtf}), and its NPS centroid was within
\V{centroidclinpct-min} to \V{centroidclinpct-max}\% (\xref{Fig.}{fig:nps}). The NPS peak of the proposed chain fell on the
same frequency sample as that of the physical scan at 70~keV on every system and at 40~keV on the GE. At 40~keV, it
was \V{flash-hypr-npspeakclin-40} and \V{alpha-hypr-npspeakclin-40} times that of the Flash and Alpha physical scans.
The windows were chosen to approximate the MTF and the NPS shape on a separate realization, so these results show how
well that choice carries over rather than an independent measure of agreement.

\begin{figure}[!htbp]
\centering
\includegraphics[width=\textwidth]{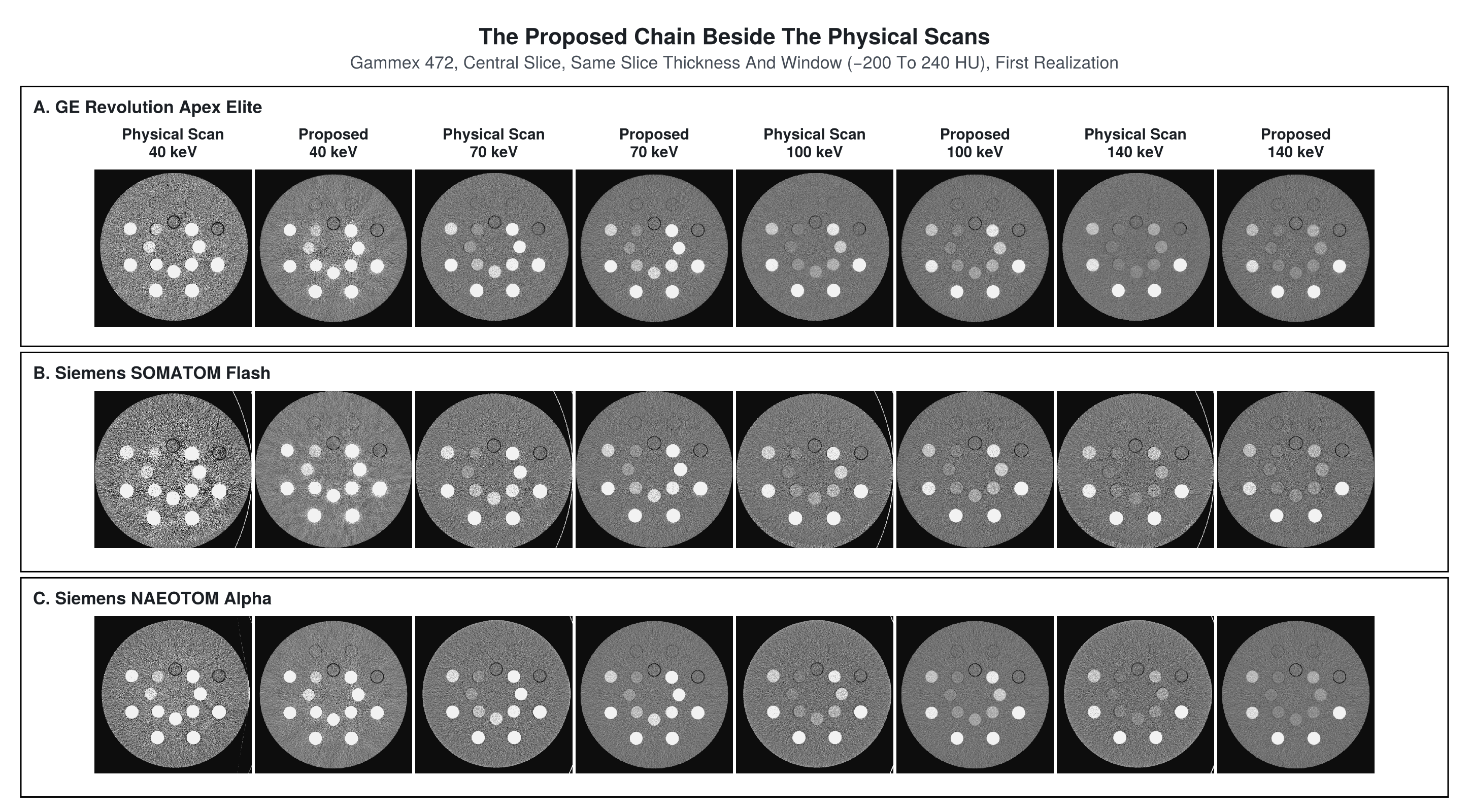}
\caption{The proposed chain beside the physical scans of the Gammex 472 phantom at 40, 70, 100, and
140~keV. \textbf{A.}--\textbf{C.} The three systems. Both images of each pair are central slices at the same slice
thickness, shown in the same window ($[-200,240]$~HU). The simulated images are of the first realization.}
\label{fig:clinical_images}
\end{figure}
\begin{table}[!htbp]
\centering
\caption{Comparison of the proposed chain with the physical scans of the Gammex 472 phantom, mean over three
realizations. The mean absolute difference is taken between the simulated and physical CT numbers over all 16
inserts, and Slope is the slope of the regression of simulated on physical HU. $\sigma$ is the HU standard
deviation in the solid-water body. The ratios are simulated values divided by physical values.}
\label{tab:clinical}
\footnotesize
\setlength{\tabcolsep}{5pt}
\begin{tabular}{lrrrrrrrr}
\toprule
& & \multicolumn{2}{c}{Sim.\ vs.\ phys.\ HU} & $\sigma$ (HU) & \multicolumn{4}{c}{Sim./phys.\ ratio}\\
\cmidrule(lr){3-4}\cmidrule(lr){6-9}
Scanner & keV & \shortstack{Mean absolute\\ difference} & Slope & Sim. / phys. & NPS centroid & NPS peak & MTF50 & MTF10\\
\midrule
GE & 40 & 36.0 & 0.984 & 36.4 / 68.9 & 0.98 & 1.00 & 1.14 & 1.06\\
 & 70 & 9.3 & 0.994 & 26.6 / 33.0 & 0.98 & 1.00 & 1.10 & 1.10\\
 & 100 & 5.5 & 0.991 & 24.3 / 23.5 & 0.95 & 1.00 & 1.08 & 1.18\\
 & 140 & 6.2 & 0.989 & 23.4 / 19.8 & 0.95 & 1.00 & 1.06 & 1.26\\
\midrule
Flash & 40 & 56.9 & 1.109 & 38.9 / 107.6 & 0.94 & 0.47 & 1.04 & 1.00\\
 & 70 & 12.0 & 1.040 & 37.1 / 48.3 & 0.95 & 1.00 & 1.02 & 1.08\\
 & 100 & 10.6 & 0.983 & 37.1 / 37.3 & 0.97 & 0.93 & 0.99 & 1.18\\
 & 140 & 15.5 & 0.951 & 37.1 / 39.1 & 0.98 & 0.93 & 0.93 & 1.25\\
\midrule
Alpha & 40 & 34.6 & 1.058 & 39.1 / 60.5 & 1.04 & 1.33 & 1.03 & 0.99\\
 & 70 & 8.9 & 1.022 & 28.2 / 37.8 & 0.99 & 1.00 & 1.03 & 1.06\\
 & 100 & 6.5 & 0.987 & 25.6 / 35.5 & 0.99 & 1.00 & 0.99 & 1.16\\
 & 140 & 9.6 & 0.965 & 24.6 / 34.8 & 1.00 & 0.92 & 0.97 & 1.31\\
\bottomrule
\end{tabular}
\end{table}

\begin{figure}[!htbp]
\centering
\includegraphics[width=\textwidth]{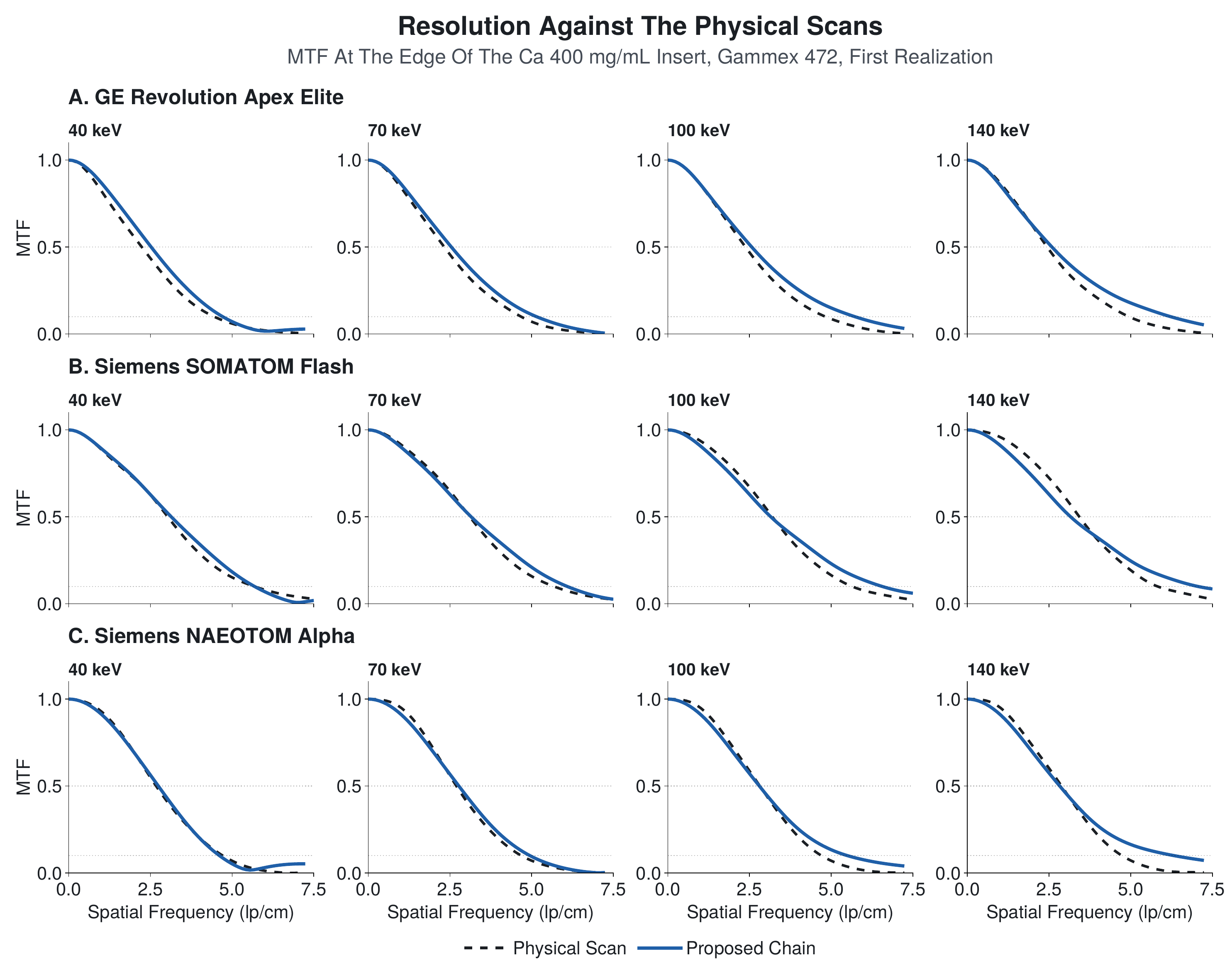}
\caption{Resolution of the proposed chain against the physical scans. The MTF was measured at the edge of the
Ca~400~mg/mL insert of the Gammex 472 phantom, first realization. \textbf{A.}--\textbf{C.} The three systems at 40,
70, 100, and 140~keV. The proposed chain is drawn in blue and the physical scan as a dashed line. The dotted lines
mark MTF values of 0.5 and 0.1.}
\label{fig:mtf}
\end{figure}
\begin{figure}[!htbp]
\centering
\includegraphics[width=\textwidth]{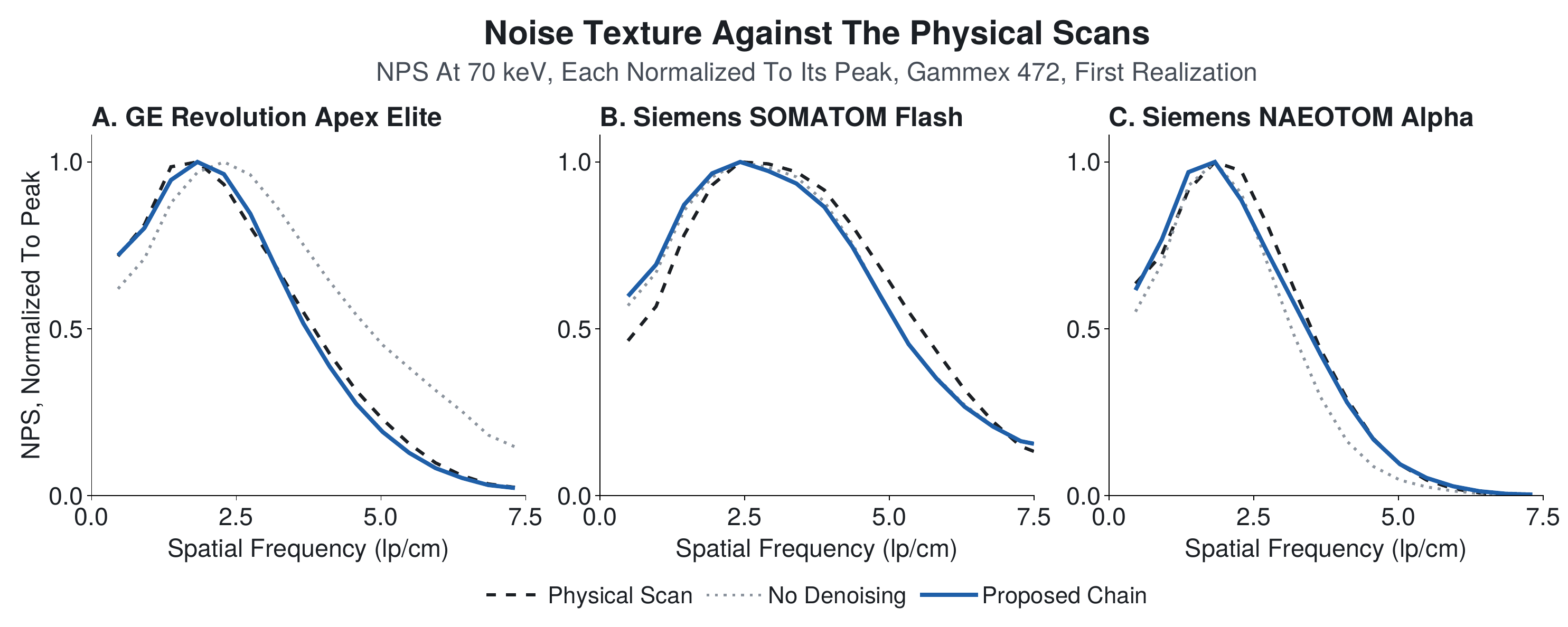}
\caption{Noise texture of the proposed chain against the physical scans. The NPS of the solid-water body at
70~keV, first realization, is normalized to its peak. \textbf{A.}--\textbf{C.} The three systems. The proposed chain is
drawn in blue, the proposed chain without denoising as a dotted gray line, and the physical scan as a dashed line. The
NPS centroid, peak frequency, and noise at every energy are given in \xref{Table}{tab:clinical}.}
\label{fig:nps}
\end{figure}
Over all 16 inserts, the CT numbers of the proposed chain agreed with the physical scans to within
\Vrange{hypr-mae-70-min}{hypr-mae-70-max}~HU at 70~keV, \Vrange{hypr-mae-100-min}{hypr-mae-100-max}~HU at 100~keV,
and \Vrange{hypr-mae-140-min}{hypr-mae-140-max}~HU at 140~keV (mean absolute difference), with regression slopes of
\V{hypr-slope-140-min} to \V{hypr-slope-70-max} (\xref{Fig.}{fig:regression}). At 40~keV, the difference rose to
\Vrange{hypr-mae-40-min}{hypr-mae-40-max}~HU, as in previous work, which traced it to the water and iodine
representation of the calcium inserts~\cite{BlackBasisVMI}. Without denoising, the 70~keV difference was
\Vrange{none-mae-70-min}{none-mae-70-max}~HU. These differences include the calibration, decomposition, and processing
of each manufacturer, so they measure the agreement of two imaging pipelines rather than accuracy.

At the dose of the physical scans, the noise of the proposed chain was \Vrange{hypr-sigmaclin-40-min}{hypr-sigmaclin-40-max}
times that of the physical scans at 40~keV and \Vrange{hypr-sigmaclin-140-min}{hypr-sigmaclin-140-max} times at
140~keV, and this ratio changed with energy differently on each system (\xref{Table}{tab:clinical}). From 70 to
40~keV, the noise of the physical scans rose by \Vrange{clinical-rise4070-min}{clinical-rise4070-max}\% and that of
the proposed chain rose by \Vrange{hypr-rise4070-min}{hypr-rise4070-max}\%. \xref{Fig.}{fig:noise_model} and
\xref{Table}{tab:noise_model} separate these curves by \xeq{eq:noise_energy}, which fits every physical series to
within \V{nm-physical-rms-max}\% with one degree of freedom, and every simulated series exactly, by construction. The
composite noise of the proposed chain was \Vrange{nm-Mratio-min}{nm-Mratio-max} times that of the physical scans, and the
spectral noise differed more. The physical scans carried \Vrange{nm-perpratio-min}{nm-perpratio-max} times the
spectral noise of the proposed chain. Their 95\% bootstrap intervals, \V{ci-perp-min} to \V{ci-perp-max} over the three
systems, treat adjacent thin slices as independent and are therefore lower bounds on the uncertainty. On the Flash,
the noise of the proposed chain was flat above 70~keV, whereas the noise of the physical Flash scan, which carried the
most spectral noise, rose most steeply toward 40~keV. The iodine CNR of the proposed chain was
\Vrange{cnr-40-min}{cnr-40-max} times that of the physical scans at 40~keV and \Vrange{cnr-70-min}{cnr-70-max} times at
70~keV (\xref{Table}{tab:cnr}).

\subsection{Checks of the noise model and the decomposition}
\label{sec:results_statistics}
\label{sec:results_verification}

The noise of the simulated measurements followed \xeq{eq:variance_model} (\xref{Table}{tab:statistics} and
\xref{Fig.}{fig:dispersion}). For the energy-integrating systems, the variance of a measurement was \V{eict-airD} times
its mean on the air rays, a value set by the units of their signal, and \Vrange{eict-dispD-min}{eict-dispD-max} times
its mean over all rays. The ratio rose as the count fell, because the subtracted scatter adds variance without adding
signal, and at the fewest counts it exceeded the air-ray value by up to \V{displowexcess-max}\%. These data do not
separate the subtracted scatter from the electronic noise. For the photon-counting system, the ratio on the air rays was
\V{alpha-disp1-air}, \V{alpha-disp2-air}, \V{alpha-disp3-air}, and \V{alpha-disp4-air} from the lowest to the highest
energy window. It was highest in the lowest window, in which charge sharing counts some photons more than once, and it
changed by at most \V{alpha-airD-gap-max}\% over all rays. One dispersion per measurement therefore described the noise
of the measurements, except in the most attenuated rays.

The decomposition reproduced the counts it received. For the two-measurement systems, two measurements determine the two
line integrals exactly. In every ray inside the parameter bounds, the expected counts at the estimate matched the
received counts to within \V{k2-worst-max} of their standard deviation, and at most \V{k2-bound-max}\% of the rays lay at
a bound. For the photon-counting system, four measurements overdetermine the two line integrals, so an exact match is not
expected. The median difference was \V{alpha-k2-median-none} of the standard deviation. \V{alpha-k2-bound-none}\% of its
rays lay at a bound, and \V{alpha-k2-bound-hypr_proj}\% after the projection-domain step.

The synthetic rays had the expected counts of the central ray of each system through $(A,C)=(0.02,25)$~g\,cm$^{-2}$, in
32 Poisson realizations of $256\times256$ rays. On these rays, the projection-domain step changed the mean counts by at
most \V{ver-bias-max}\% for every system, weighting, and local fit, as \xeq{eq:conditional} predicts. The noise
estimated from the half-acquisitions agreed with the noise between two independent realizations to within a ratio of
\V{noisecheck-min} to \V{noisecheck-max} at 40, 70, and 140~keV on every system.

\subsection{Application to the XCAT heart}
\label{sec:results_cardiac}

The XCAT heart tests the proposed chain as a VIT would use it (\xref{Fig.}{fig:cardiac}). The noise-free references themselves
did not fully resolve the coronary lumen. At 70~keV, they recovered
\Vrange{reference-rectruthpct-70-min}{reference-rectruthpct-70-max}\% of the lumen contrast of the ground truth. The
proposed chain kept \Vrange{hypr-recnfpct-70-min}{hypr-recnfpct-70-max}\% of the lumen contrast of the noise-free reference at
70~keV and \Vrange{hypr-recnfpct-40-min}{hypr-recnfpct-40-max}\% at 40~keV, and it reduced the noise of the heart at
40~keV from \Vrange{none-heartsigma-40-min}{none-heartsigma-40-max} to
\Vrange{hypr-heartsigma-40-min}{hypr-heartsigma-40-max}~HU. Neither step pools across slices or detector rows, so the kept contrast
does not depend on the coronary arteries being uniform along $z$.

\begin{figure}[!htbp]
\centering
\includegraphics[width=\textwidth]{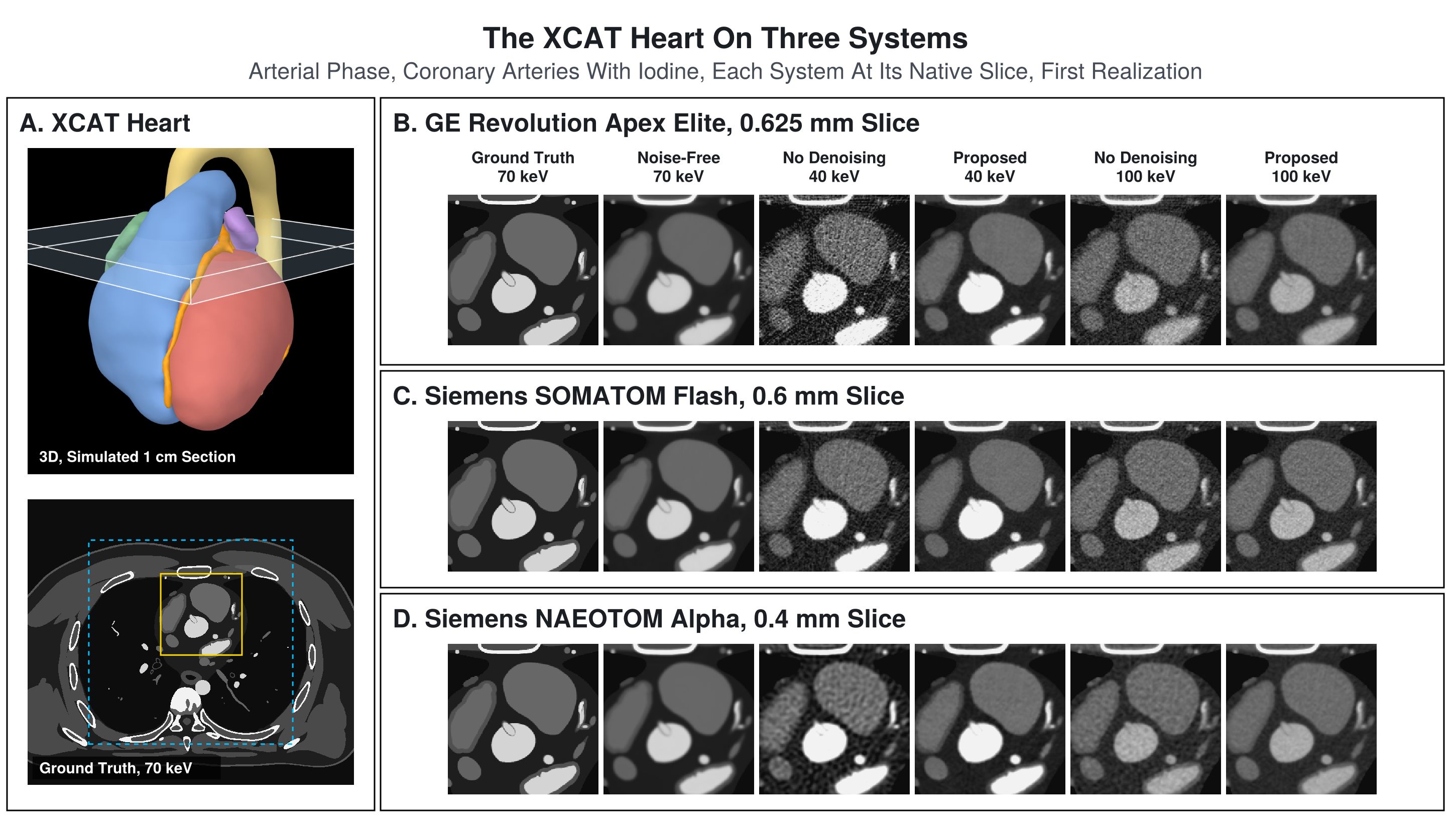}
\caption{The XCAT heart on the three systems, arterial phase, first realization. \textbf{A.} The heart in
three dimensions from the left anterior oblique with the simulated 1~cm section, and the ground truth of the whole
chest at the center of the section at 70~keV, with the 200~mm reconstructed field (dashed) and the 80~mm region of
panels B to D (solid). \textbf{B.}--\textbf{D.} Each system on its cardiac grid at its native slice thickness, for the
slice with the most coronary lumen and calcified plaque. The panels show the ground truth box-averaged onto the grid
and the noise-free reference at 70~keV, then the proposed chain without denoising and the proposed chain at 40 and at
100~keV. The windows are $[-160,600]$~HU at 70~keV, $[-300,1200]$~HU at 40~keV, and $[-160,450]$~HU at 100~keV.}
\label{fig:cardiac}
\end{figure}

\section{Discussion}
\label{sec:discussion}

This study shows that one open-source chain can form the VMIs of rapid kV-switching, dual-source, and photon-counting systems
with the resolution and noise texture of each, at the dose of their physical scans. Only its pair of reconstruction
windows differed between the systems. Compared with the same chain without denoising, it reduced the 40~keV noise by
\Vrange{sigmared-40-min}{sigmared-40-max}\% and the 40~keV CT-number error by \Vrange{madred-40-min}{madred-40-max}\%
(\xref{Table}{tab:gammex}), and its MTF50 and NPS centroid were within \V{mtf50clinpct-min} to
\V{mtf50clinpct-max}\% and \V{centroidclinpct-min} to \V{centroidclinpct-max}\% of the physical scans at every energy
(\xref{Figs.}{fig:mtf} and~\xrefn{fig:nps}). The noise magnitude was not used to choose the windows. At low energies it
was lower than that of the physical scans, because the physical scans kept more spectral noise.

What is new in the proposed chain is that VMI formation no longer depends on the platform. Its two denoising steps make
this possible, and they differ from the HYPR-LR of Leng et al.~\cite{Leng2011} in where HYPR-LR is applied and how its
weights are set. Both of its denoising steps follow the HYPR-LR principle of \xeq{eq:hypr_lr}, around the decomposition of Black
et al.~\cite{BlackBasisVMI} and the ACNR of Kalender et al.~\cite{Kalender1988}. Applied to the counts of each ray, with their total as the composite, HYPR-LR can
reduce the low-count error of the decomposition, which no step after the decomposition can. Applied to the VMIs, in its additive
form, it reduces the spectral noise while the minimum-noise VMI stays unfiltered. Its weights reduce the averaging at
edges of the composite instead of weighting every neighbor alike, and the width of the image-domain window is selected
from each acquisition. The weights resemble those of bilateral filters~\cite{Tomasi1998} in their joint form, and the local plane fit of the
projection-domain step resembles the local linear model of guided filters~\cite{He2013}.
In both, the composite is the guide, but the scale of the weights is set by the noise of each step. Like these methods, the proposed chain is not
iterative and needs no training data.

The two denoising steps perform different tasks (\xref{Fig.}{fig:noise_blocks}). The low-count error of the decomposition
originates in the counts, so only the projection-domain step can reduce it, and its neighborhood is kept small. A
coronary artery a few millimeters across changes the total count of a ray by less than its noise, and a wider
neighborhood would spread its spectral information. After reconstruction, every view has contributed to each voxel, so the same artery stands well above the noise of the
minimum-noise VMI. The image-domain step can then remove the spectral noise of the basis images while its weights stop
at the artery.

Three details of the proposed chain also matter for its noise. First, the two reconstruction windows are applied to the
uncorrelated pair, not to the water and iodine images. Applied to the water and iodine images, the two windows gave them
different noise textures, so their anticorrelated noise no longer canceled in the VMIs. Without denoising, the noise at
70~keV then rose by up to a factor of \V{pw-ratio-max} (\xref{Fig.}{fig:pair_windows}). Second, the projection-domain
step pools only views of the same parity. The odd- and even-view halves therefore stay independent, and the image-domain
step can estimate the noise from their difference. Third, ACNR is applied to the complementary image only, so the
minimum-noise VMI is left unchanged.

The noise model of \xeq{eq:noise_energy} shows why the physical VMIs were noisier at low energies
(\xref{Fig.}{fig:noise_model}). It describes the noise of a VMI series with three numbers: the noise of the minimum-noise
VMI, the spectral noise, and their correlation. It fit every physical series to within \V{nm-physical-rms-max}\%. The
noise of the minimum-noise VMI of the proposed chain was \Vrange{nm-Mratio-min}{nm-Mratio-max} times that of the physical
scans, but the physical scans carried \Vrange{nm-perpratio-min}{nm-perpratio-max} times as much spectral noise. Spectral
noise grows away from the minimum-noise energy, so this explains the steeper rise of the physical noise toward 40~keV.
The data do not show where the extra spectral noise comes from. The processing of each manufacturer may remove less of it
than the proposed chain, or the physical measurements may carry more of it than the simulated ones. For a VIT that must
predict the noise of one system, the spectral noise is therefore a second quantity to approximate, beyond the resolution
and noise texture that the windows set. Because it enters every VMI linearly, one setting per system could adjust it.

Several steps of the proposed chain assume Poisson counts, and the corrected measurements of a CT system are not exactly
Poisson. For two measurements, the departure from Poisson statistics does not change the decomposition, which reproduces the
counts it receives. The
single dispersion per measurement described the simulated measurements except in the most attenuated rays of the energy-integrating systems, where
subtracted scatter and electronic noise raised the variance by up to \V{displowexcess-max}\%. There, the
projection-domain weights pool less than intended, and the reduction of the low-count error by the projection-domain step is approximate.

This study has limitations. First, the simulated data were generated with the same spectral model that the
decomposition uses, so the effect of a mismatched spectral model was not tested, and the proposed chain was not applied
to measured projections. The comparison with physical scans tests the spectral model indirectly, however, and the 70~keV
CT numbers differed from those of the physical scans by \V{hypr-mae-70-mean}~HU on average. Second, the two exposures of
the rapid kV-switching and dual-source acquisitions were simulated along the same ray paths, whereas on physical systems
they must first be brought onto common ray paths. The proposed chain starts from paired measurements, so it does not
change, but the pairing adds an interpolation that the simulations did not include. The dual-source acquisition was
also simulated with both tubes over the full field and without cross-scatter, and its outer rim was excluded from the
evaluation. Third, the physical scans were compared only through the VMIs of the manufacturers, whose kernels the
reconstruction windows only approximate. Both were measured on the same phantom, at the same dose and slice thickness,
and in the same regions, so the comparison is direct, and the spectral noise that the physical VMIs kept could be
approximated by one more setting per system. Fourth, the MTF was measured on a high-contrast edge, and resolution at low
contrast, resolution along the patient axis, and task-based detectability were not evaluated. The coronary lumen
contrast on the XCAT heart gives a first measure for small structures at lower contrast. Fifth, the electronic noise of
the rapid kV-switching detector has not been published, and one value was chosen for both energy-integrating detectors.
The denoising steps measure every noise level from the acquisition, however, so they adapt to the electronic noise that
is present. Sixth, each acquisition was simulated at one dose, in three realizations, on phantoms and one computational
anatomy without motion. Other acquisition mechanisms, such as layered detectors and split filters, enter the proposed
chain in the same way, through the spectral response of their measurements, but were not evaluated. Seventh, the
proposed chain was not compared with other denoisers on the same measurements. Its aim, however, is agreement with the
VMIs of physical systems, which the physical scans measure directly. Finally, a water and iodine basis cannot represent
calcium exactly, which causes the 40~keV difference from the physical scans on the calcium inserts.

Within these limits, the proposed chain provides VITs with the image-formation step between the simulated acquisition
and the evaluation~\cite{Abadi2020,Samei2025}. It serves two kinds of trial. When systems are compared, one chain forms the VMIs
of all of them, so the differences reflect the acquisitions and the reconstruction windows rather than proprietary
denoising. Because the endpoints of such trials are often image-analysis tasks~\cite{Tushar2025}, the same processing
also keeps comparisons of detection, segmentation, or quantification free of proprietary denoising. When a trial must predict the images of one clinical system, the windows approximate its resolution and noise
texture, and its retained spectral noise and composite noise would also need to be approximated. The proposed chain can
follow any simulator that provides the spectral response of its measurements, such as DukeSim or
XCIST~\cite{Abadi2019TMI,Wu2022}. In this way, the proposed chain extends to
VMIs the comparison of resolution and noise texture across manufacturers that is established for conventional
CT~\cite{Solomon2012,Winslow2017}. On the XCAT heart, whose coronary arteries cross the slices obliquely, the proposed chain
kept \Vrange{hypr-recnfpct-40-min}{hypr-recnfpct-70-max}\% of the lumen contrast of the noise-free reference at 40 and
70~keV without pooling across slices.

Beyond simulation, the proposed chain needs only the spectral response of the measurements, which can be measured on a physical system,
and it measures every noise level from the acquisition. Once the measurements of each ray are paired, it is therefore
not specific to simulated data. On the projections of a
physical system, the proposed chain could also give an open-source reference. The VMIs of the manufacturer, or of a new
denoising method, could then be compared with its VMIs from the same measurements.

\section{Conclusion}
\label{sec:conclusion}

In conclusion, the proposed chain forms the VMIs of any spectral CT platform with the same processing. It applies
HYPR-LR in the projection domain, before material decomposition, and in the image domain, after reconstruction, without
combining detector rows or slices. On simulated rapid kV-switching, dual-source, and photon-counting acquisitions, it
reduced the noise of the VMIs at every energy and their low-energy CT-number error. Compared with physical scans of the same
phantom on the same three systems, with one pair of reconstruction windows per system, its resolution and noise texture
differed by \V{mtf50clinabs-mean}\% and \V{centroidclinabs-mean}\% on average, and its 70~keV CT numbers differed by
\V{hypr-mae-70-mean}~HU. The remaining difference in noise lay mainly in the spectral noise. Built into the open-source
CT simulator \texttt{BasisSimulator.jl}, the proposed chain gives VITs of spectral CT one image-formation step for every
simulated system. It should next be applied to measured projections and to the layered-detector and split-filter
systems that were not simulated here.

\section*{Acknowledgments}
This work was supported in part by the National Heart, Lung, and Blood Institute of the National Institutes of Health under award R01HL170149.

\section*{Use of AI tools}
AI tools were used to assist in preparing the manuscript and its associated code. The authors reviewed every part of
the text and code and take full responsibility for the content.

\section*{Conflict of interest}
The authors have no relevant conflicts of interest to disclose.

\section*{Data and code availability}
The proposed chain is included in the open-source \texttt{BasisSimulator.jl} package from version 0.15.0
(\url{https://github.com/MolloiLab/BasisSimulator.jl}). Version 0.16.6~\cite{BasisSimulatorZenodo}, archived as doi:10.5281/zenodo.24092803, was used with CUDA.jl 6 for
every simulation in this paper. The simulated
acquisitions can be reproduced with the package, and the Gammex 472 phantom is provided in its documentation. The
physical scans of the Gammex 472 phantom are available from the corresponding author on reasonable request.

\clearpage
\setcounter{figure}{0}
\setcounter{table}{0}
\renewcommand{\thefigure}{S\arabic{figure}}
\renewcommand{\thetable}{S\arabic{table}}
\begin{center}
  {\LARGE\scshape Supplementary Material}
\end{center}

\begin{figure}[!htbp]
\centering
\includegraphics[width=\textwidth]{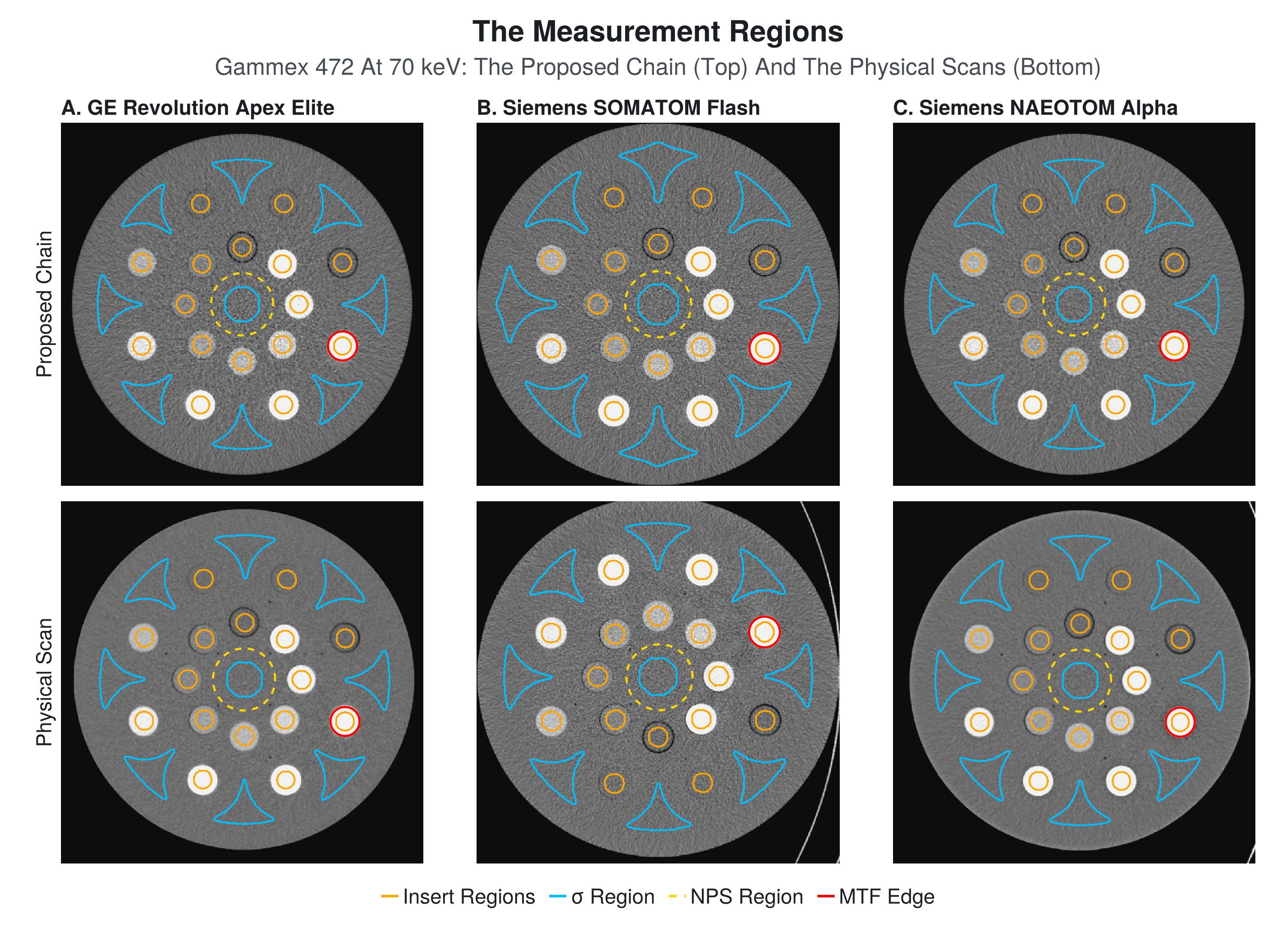}
\caption{Measurement regions on the 70~keV Gammex 472 VMIs. \textbf{A.}--\textbf{C.} The three systems. The upper
row shows the proposed chain, first realization, central slice, and the lower row the physical scan, mean of the
measured central slices. Orange marks the 16 insert regions, 0.6 times the radius of each insert. Blue marks the
uniform regions of the solid-water body used for the noise. Gold marks the 30~mm disk within which the NPS was
measured. Red marks the edge of the Ca~400~mg/mL insert used for the MTF. On the SOMATOM Definition Flash, the phantom
had a different orientation in the physical scan, and the regions follow it.}
\label{fig:rois}
\end{figure}

\begin{figure}[!htbp]
\centering
\includegraphics[width=\textwidth]{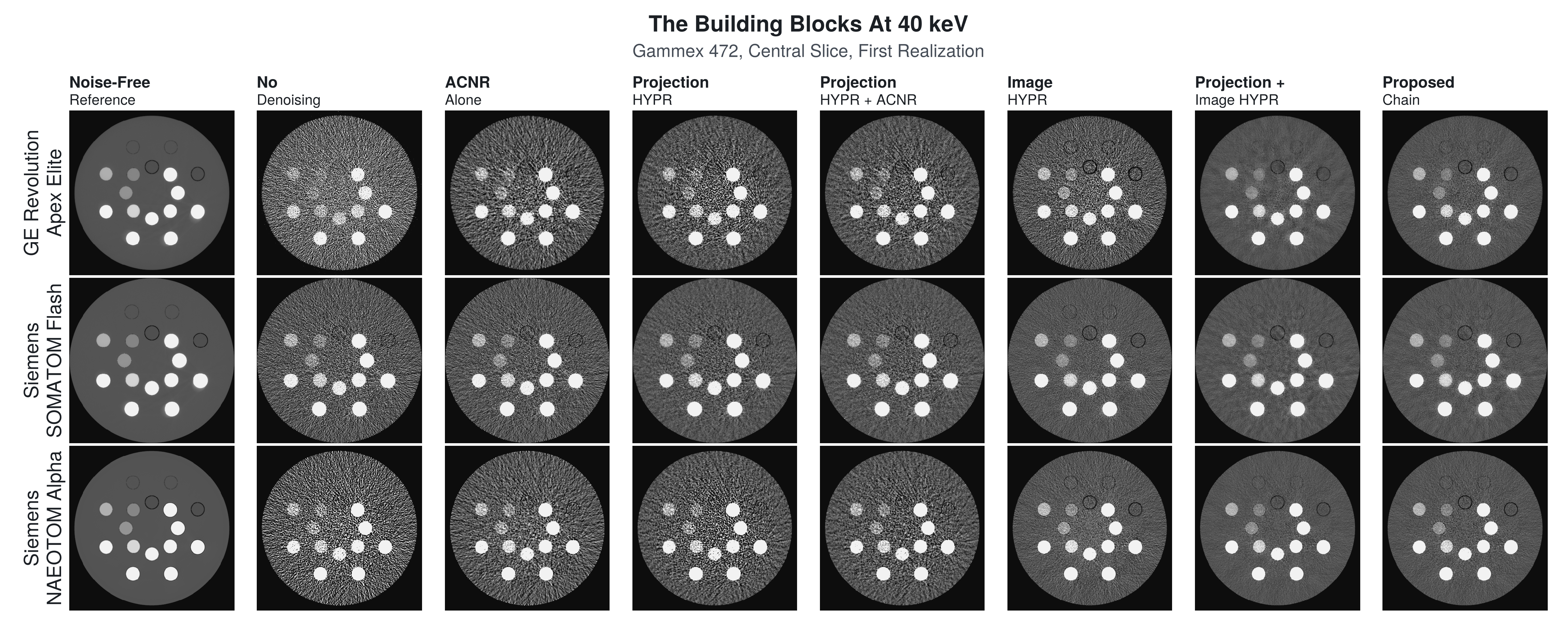}
\caption{Simulated Gammex 472 VMIs of each building block at 40~keV, central slice, first realization. Rows are
the three systems, and columns the noise-free reference and the building blocks of \xref{Fig.}{fig:noise_blocks}. All
images are shown in the same window ($[-200,500]$~HU).}
\label{fig:blocks_images}
\end{figure}

\begin{figure}[!htbp]
\centering
\includegraphics[width=\textwidth]{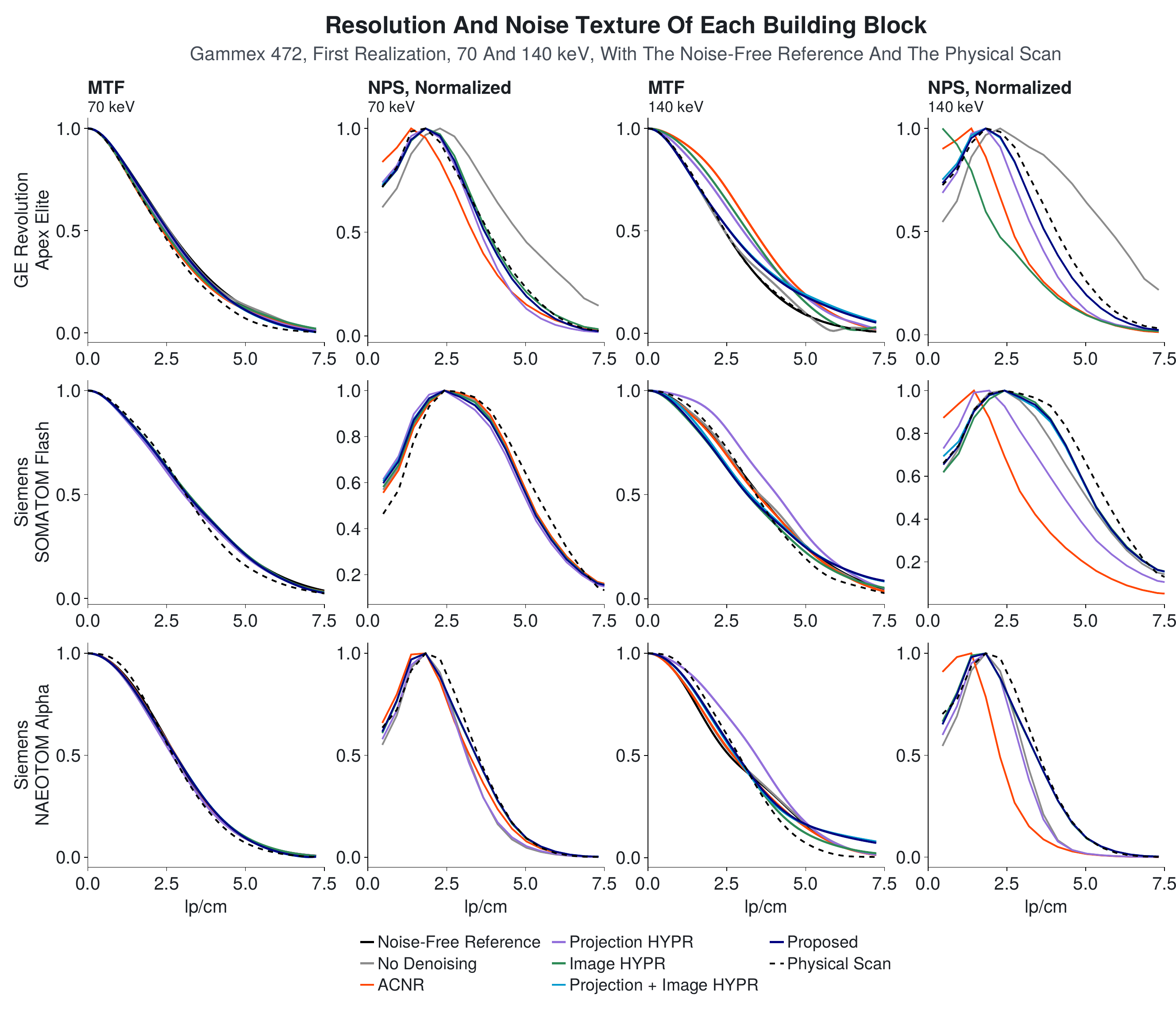}
\caption{MTF and NPS of each building block at 70 and 140~keV, first Gammex 472 realization, with the noise-free
reference and the physical scan. Rows are the three systems. The MTF was measured at the edge of the Ca~400~mg/mL
insert, and each NPS is normalized to its peak.}
\label{fig:block_quality}
\end{figure}

\begin{figure}[!htbp]
\centering
\includegraphics[width=\textwidth]{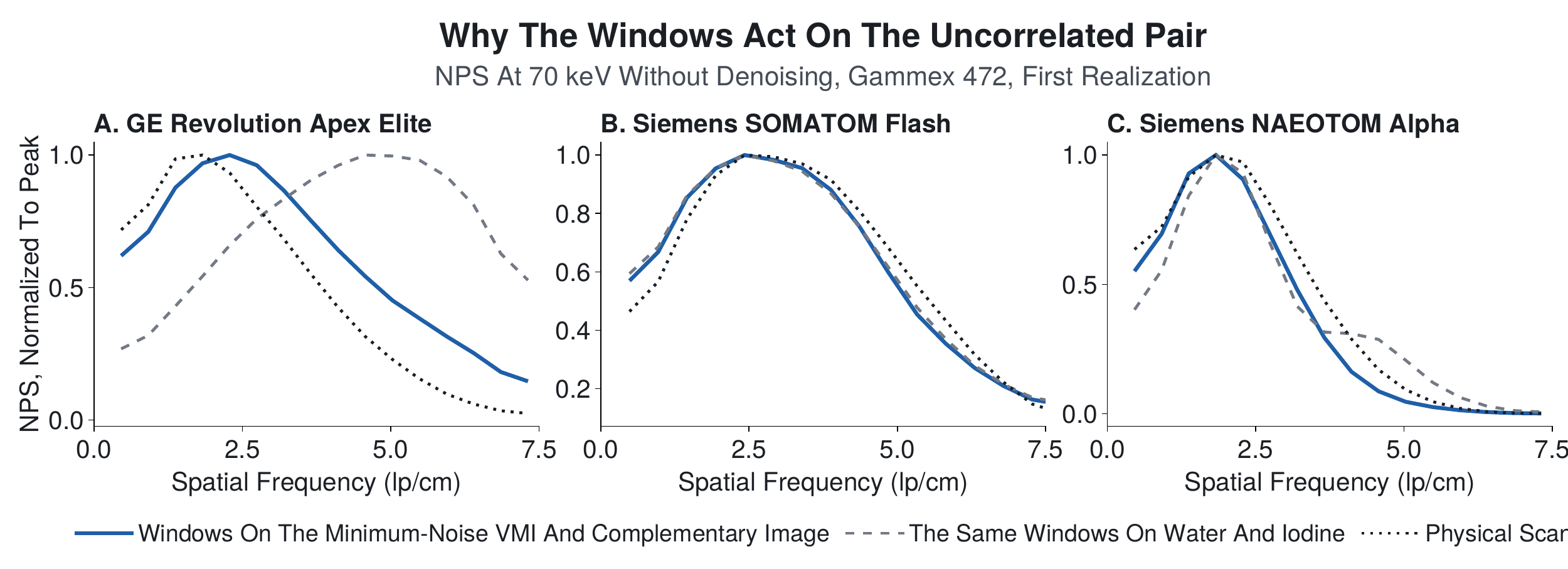}
\caption{NPS at 70~keV with the reconstruction windows on the pair and on the water and iodine images.
\textbf{A.}--\textbf{C.} The three systems, first Gammex 472 realization, without denoising. The blue line shows the
chosen windows applied to the minimum-noise VMI and the complementary image, the gray dashed line the same two windows
applied to the water and iodine images, and the dotted line the physical scan. Each NPS is normalized to its peak.}
\label{fig:pair_windows}
\end{figure}

\begin{figure}[!htbp]
\centering
\includegraphics[width=\textwidth]{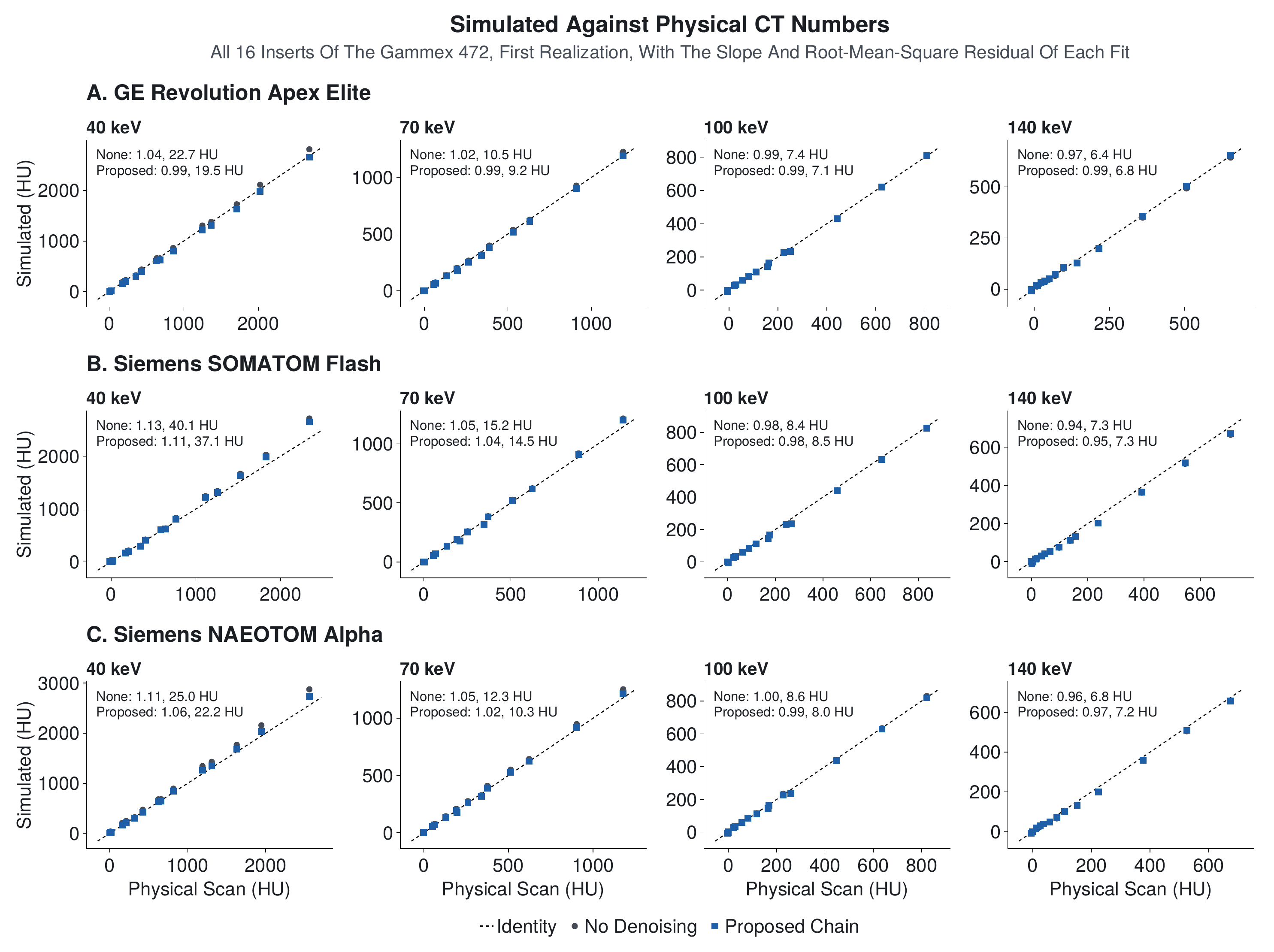}
\caption{Simulated against physical CT numbers of all 16 inserts of the Gammex 472 phantom, first realization.
\textbf{A.}--\textbf{C.} The three systems at 40, 70, 100, and 140~keV. The proposed chain is drawn in blue and the
proposed chain without denoising in gray. The note in each panel gives the slope and the root-mean-square residual of
the least-squares fit of each (None: without denoising). The dashed line is the identity.}
\label{fig:regression}
\end{figure}

\begin{figure}[!htbp]
\centering
\includegraphics[width=\textwidth]{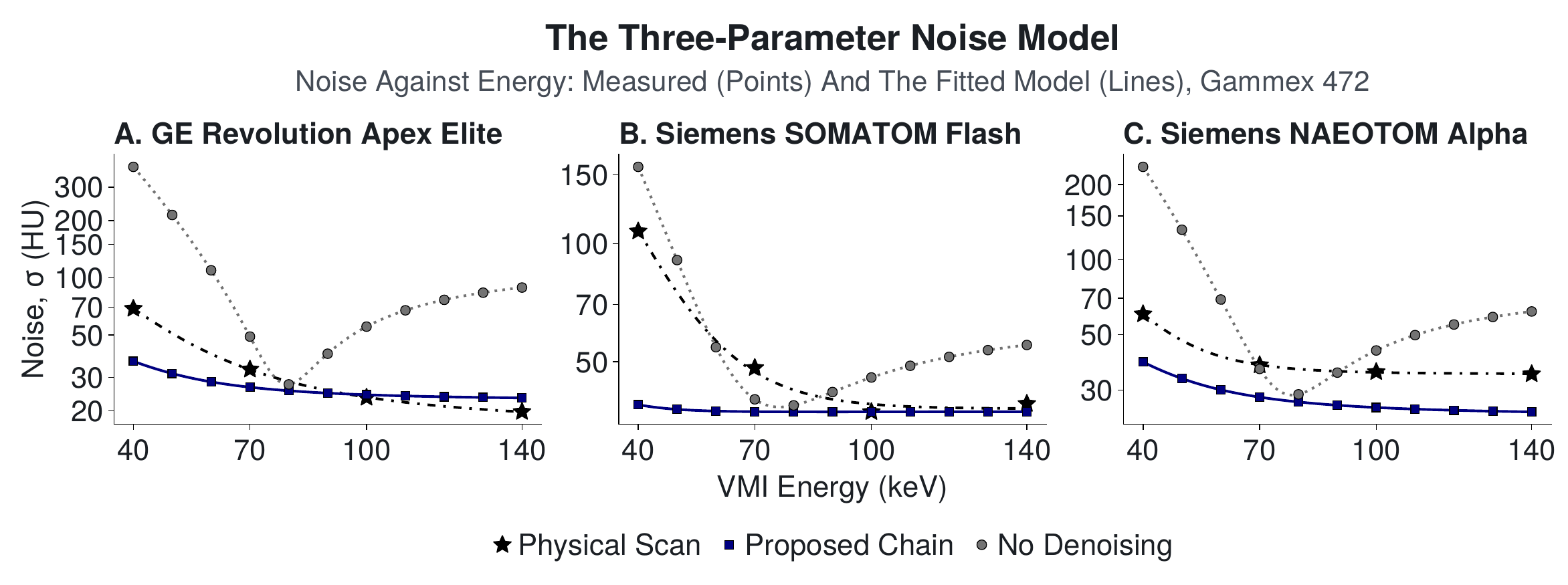}
\caption{Noise against VMI energy with the fitted noise model. \textbf{A.}--\textbf{C.} The three systems. The
markers show the standard deviation of the CT number in the solid-water body of the Gammex 472 phantom for the physical
scan, the proposed chain, and the proposed chain without denoising (first realization), and the lines show the fit of
each by \xeq{eq:noise_energy}. The vertical axis is logarithmic.}
\label{fig:noise_model}
\end{figure}

\begin{figure}[!htbp]
\centering
\includegraphics[width=\textwidth]{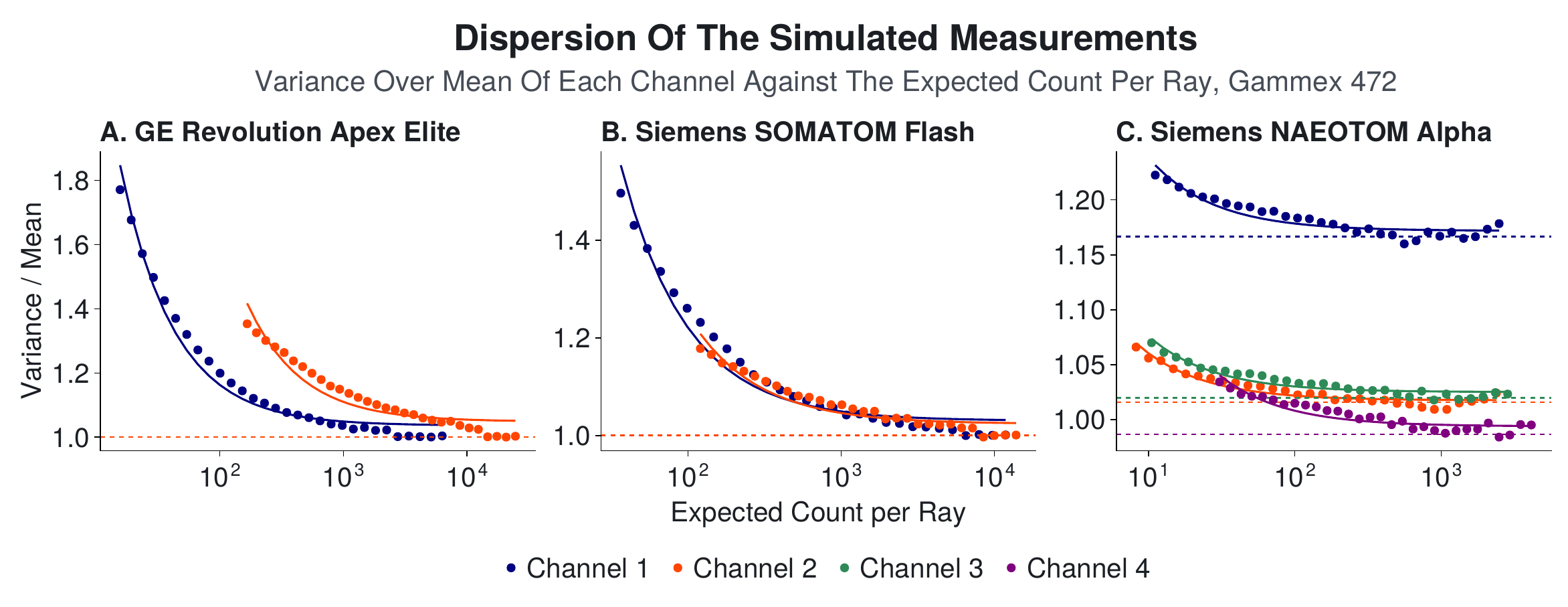}
\caption{Dispersion of the simulated measurements. \textbf{A.}--\textbf{C.} The three systems. The markers show the
ratio of the variance to the mean of every measurement against its expected count per ray, over the three Gammex 472
realizations, the solid lines the fit $D_k(1+s_k^2/\lambda)$, and the dashed lines the dispersion measured on the air
rays.}
\label{fig:dispersion}
\end{figure}

\clearpage
\begin{table}[!htbp]
\centering
\caption{Noise against VMI energy, written as one covariance of the basis pair (\xeq{eq:noise_energy}) in the
coordinates of the reconstruction pair of each system: the noise $\sigma_M$ of the composite (HU at
$E_{\mathrm R}$), the noise $\sigma_\perp$ of the complement (mg/mL of iodine), their correlation $\rho$, the
complement noise retained relative to the chain without denoising, and the root-mean-square misfit of
$\sigma(E)$. Simulated arms are fitted at 11 energies from 40 to 140~keV (first realization) and the physical
scans at 40, 70, 100, and 140~keV.}
\label{tab:noise_model}
\footnotesize
\setlength{\tabcolsep}{5pt}
\begin{tabular}{llccccc}
\toprule
System & Images & $\sigma_M$ (HU) & $\sigma_\perp$ (mg/mL) & $\rho$ & Retained $\sigma_\perp$ (\%) & Misfit (\%)\\
\midrule
GE & Physical scan & 28.5 & 0.56 & 1.00 & 9 & 0.3\\
 & No denoising & 27.5 & 6.07 & $-$0.06 & 100 & 0.0\\
 & \textbf{Proposed} & 25.5 & 0.15 & 0.55 & 2 & 0.0\\
\addlinespace
Flash & Physical scan & 43.5 & 1.28 & 0.45 & 51 & 2.9\\
 & No denoising & 38.3 & 2.50 & $-$0.05 & 100 & 0.0\\
 & \textbf{Proposed} & 37.3 & 0.17 & $-$0.26 & 7 & 0.0\\
\addlinespace
Alpha & Physical scan & 36.5 & 0.62 & 0.33 & 17 & 0.3\\
 & No denoising & 28.7 & 3.75 & $-$0.04 & 100 & 0.0\\
 & \textbf{Proposed} & 27.0 & 0.23 & 0.83 & 6 & 0.0\\
\bottomrule
\end{tabular}
\end{table}

\begin{table}[!htbp]
\centering
\caption{Iodine contrast-to-noise ratio of the 2, 5, and 10~mg/mL inserts at 40 and 70~keV,
$(\mathrm{HU}_{\mathrm I}-\mathrm{HU}_{\mathrm{body}})/\sqrt{(\sigma_{\mathrm I}^2+\sigma_{\mathrm{body}}^2)/2}$, each $\sigma$
measured within its own region by the same procedure on the physical and the simulated slices: the physical
scan, and the simulated chain without denoising and proposed (mean over three realizations).}
\label{tab:cnr}
\footnotesize
\begin{tabular}{llrrrrrr}
\toprule
& & \multicolumn{3}{c}{40 keV} & \multicolumn{3}{c}{70 keV}\\
\cmidrule(lr){3-5}\cmidrule(lr){6-8}
Scanner & Image & I 2 & I 5 & I 10 & I 2 & I 5 & I 10\\
\midrule
GE & Physical scan & 2.0 & 5.4 & 10.4 & 1.5 & 3.6 & 7.2\\
 & No denoising & 0.4 & 0.9 & 1.7 & 1.1 & 2.3 & 3.9\\
 & \textbf{Proposed} & 3.1 & 6.9 & 13.7 & 1.8 & 4.1 & 7.6\\
\midrule
Flash & Physical scan & 1.3 & 2.8 & 4.6 & 1.0 & 2.3 & 4.1\\
 & No denoising & 0.9 & 2.1 & 3.9 & 1.2 & 2.8 & 5.0\\
 & \textbf{Proposed} & 3.3 & 8.3 & 15.1 & 1.3 & 3.0 & 5.6\\
\midrule
Alpha & Physical scan & 2.3 & 6.2 & 12.0 & 1.2 & 3.2 & 6.3\\
 & No denoising & 0.7 & 1.7 & 3.2 & 1.6 & 3.5 & 6.3\\
 & \textbf{Proposed} & 3.1 & 7.1 & 14.9 & 1.9 & 4.2 & 8.0\\
\bottomrule
\end{tabular}
\end{table}

\begin{table}[!htbp]
\centering
\caption{Statistics of the simulated measurements. $D_k$ is the ratio of the variance of measurement $k$ to its
mean, from the air rays and from the fit $\mathrm{Var}/\lambda=D_k(1+s_k^2/\lambda)$ over every ray of the three
Gammex 472 realizations, and $s_k^2$ is the variance in counts that the expected count does not carry (subtracted
scatter and electronic noise). The last columns give the ratio at the fewest counts per ray.}
\label{tab:statistics}
\footnotesize
\setlength{\tabcolsep}{4pt}
\begin{tabular}{lcccccc}
\toprule
& & \multicolumn{2}{c}{$D_k$} & & \multicolumn{2}{c}{Fewest counts}\\
\cmidrule(lr){3-4}\cmidrule(lr){6-7}
System & $k$ & Air & Fit & $s_k$ & Counts & Var$/\lambda$\\
\midrule
GE ($K=2$) & 1 & 1.00 & 1.04 & 3.5 & 16 & 1.77\\
 & 2 & 1.00 & 1.05 & 7.7 & 167 & 1.35\\
\addlinespace
Flash ($K=2$) & 1 & 1.00 & 1.03 & 4.3 & 36 & 1.50\\
 & 2 & 1.00 & 1.02 & 4.7 & 121 & 1.18\\
\addlinespace
Alpha ($K=4$) & 1 & 1.17 & 1.17 & 0.8 & 11 & 1.22\\
 & 2 & 1.02 & 1.02 & 0.6 & 8 & 1.07\\
 & 3 & 1.02 & 1.03 & 0.7 & 10 & 1.07\\
 & 4 & 0.99 & 0.99 & 1.2 & 31 & 1.03\\
\bottomrule
\end{tabular}
\end{table}


\begin{thebibliography}{99}

\bibitem{Alvarez1976}
R.~E. Alvarez and A.~Macovski, ``Energy-selective reconstructions in X-ray computerised tomography,''
\textit{Physics in Medicine \& Biology} \textbf{21}, 733--744 (1976). doi:10.1088/0031-9155/21/5/002.

\bibitem{McCollough2015}
C.~H. McCollough, S.~Leng, L.~Yu, and J.~G. Fletcher, ``Dual- and multi-energy CT: Principles, technical approaches, and clinical applications,''
\textit{Radiology} \textbf{276}, 637--653 (2015). doi:10.1148/radiol.2015142631.

\bibitem{McCollough2020}
C.~H. McCollough, K.~Boedeker, D.~Cody, X.~Duan, T.~Flohr, S.~S. Halliburton, J.~Hsieh, R.~R. Layman, and N.~J. Pelc, ``Principles and applications of multienergy CT: Report of AAPM Task Group 291,''
\textit{Medical Physics} \textbf{47}, e881--e912 (2020). doi:10.1002/mp.14157.

\bibitem{Flohr2020}
T.~Flohr, M.~Petersilka, A.~Henning, S.~Ulzheimer, J.~Ferda, and B.~Schmidt, ``Photon-counting CT review,''
\textit{Physica Medica} \textbf{79}, 126--136 (2020). doi:10.1016/j.ejmp.2020.10.030.

\bibitem{Abadi2020}
E.~Abadi, W.~P. Segars, B.~M.~W. Tsui, P.~E. Kinahan, N.~Bottenus, A.~F. Frangi, A.~Maidment, J.~Lo, and E.~Samei, ``Virtual clinical trials in medical imaging: a review,''
\textit{Journal of Medical Imaging} \textbf{7}, 042805 (2020). doi:10.1117/1.JMI.7.4.042805.

\bibitem{Abadi2019TMI}
E.~Abadi, B.~Harrawood, S.~Sharma, A.~Kapadia, W.~P. Segars, and E.~Samei, ``DukeSim: A realistic, rapid, and scanner-specific simulation framework in computed tomography,''
\textit{IEEE Transactions on Medical Imaging} \textbf{38}, 1457--1465 (2019). doi:10.1109/TMI.2018.2886530.

\bibitem{McCabe2025}
C.~McCabe, B.~Harrawood, E.~Samei, and E.~Abadi, ``In silico modeling of a clinical photon-counting CT system: verification and validation,''
\textit{Medical Physics} \textbf{52}, 3840--3853 (2025). doi:10.1002/mp.17886.

\bibitem{Black2026}
D.~Black, H.~Khodajou-Chokami, and S.~Molloi, ``BasisSimulator.jl: Open-source polychromatic CT simulation with a GPU-portable reconstruction stack,''
\textit{SoftwareX} \textbf{35}, 102910 (2026). doi:10.1016/j.softx.2026.102910.

\bibitem{Dahal2025}
L.~Dahal, M.~Ghojoghnejad, L.~Vancoillie, D.~Ghosh, Y.~Bhandari, D.~Kim, F.~C. Ho, F.~I. Tushar, S.~Luo, K.~J. Lafata, E.~Abadi, E.~Samei, J.~Y. Lo, and W.~P. Segars, ``XCAT 3.0: A comprehensive library of personalized digital twins derived from CT scans,''
\textit{Medical Image Analysis} \textbf{103}, 103636 (2025). doi:10.1016/j.media.2025.103636.

\bibitem{Tushar2025}
F.~I. Tushar, L.~Vancoillie, C.~McCabe, A.~Kavuri, L.~Dahal, B.~Harrawood, M.~Fryling, M.~Zarei, S.~Sotoudeh-Paima, F.~C. Ho, D.~Ghosh, M.~R. Harowicz, T.~D. Tailor, S.~Luo, W.~P. Segars, E.~Abadi, K.~J. Lafata, J.~Y. Lo, and E.~Samei, ``Virtual lung screening trial (VLST): An in silico study inspired by the national lung screening trial for lung cancer detection,''
\textit{Medical Image Analysis} \textbf{103}, 103576 (2025). doi:10.1016/j.media.2025.103576.

\bibitem{Abadi2024}
E.~Abadi, B.~Barufaldi, M.~Lago, A.~Badal, C.~Mello-Thoms, N.~Bottenus, K.~A. Wangerin, M.~Goldburgh, L.~Tarbox, E.~Beaucage-Gauvreau, A.~F. Frangi, A.~Maidment, P.~E. Kinahan, H.~Bosmans, and E.~Samei, ``Toward widespread use of virtual trials in medical imaging innovation and regulatory science,''
\textit{Medical Physics} \textbf{51}, 9394--9404 (2024). doi:10.1002/mp.17442.

\bibitem{Samei2025}
E.~Samei, E.~Abadi, P.~Bakic, K.~Bliznakova, H.~Bosmans, A.-K. Carton, A.~F. Frangi, S.~Glick, J.~Y. Lo, P.~Kinahan, A.~Maidment, F.~Ria, I.~Sechopoulos, W.~P. Segars, R.~Tanaka, and L.~Vancoillie, ``Virtual imaging trials in medicine: A brief takeaway of the lessons from the first international summit,''
\textit{Medical Physics} \textbf{52}, 1950--1959 (2025). doi:10.1002/mp.17587.

\bibitem{Kalender1988}
W.~A. Kalender, E.~Klotz, and L.~Kostaridou, ``An algorithm for noise suppression in dual energy CT material density images,''
\textit{IEEE Transactions on Medical Imaging} \textbf{7}, 218--224 (1988). doi:10.1109/42.7785.

\bibitem{Grant2014}
K.~L. Grant, T.~G. Flohr, B.~Krauss, M.~Sedlmair, C.~Thomas, and B.~Schmidt, ``Assessment of an advanced image-based technique to calculate virtual monoenergetic computed tomographic images from a dual-energy examination to improve contrast-to-noise ratio in examinations using iodinated contrast media,''
\textit{Investigative Radiology} \textbf{49}, 586--592 (2014). doi:10.1097/RLI.0000000000000060.

\bibitem{Sellerer2018}
T.~Sellerer, P.~B. No\"el, M.~Patino, A.~Parakh, S.~Ehn, S.~Zeiter, J.~A. Holz, J.~Hammel, A.~A. Fingerle, F.~Pfeiffer, D.~Maintz, E.~J. Rummeny, D.~Muenzel, and D.~V. Sahani, ``Dual-energy CT: a phantom comparison of different platforms for abdominal imaging,''
\textit{European Radiology} \textbf{28}, 2745--2755 (2018). doi:10.1007/s00330-017-5238-5.

\bibitem{Greffier2024}
J.~Greffier, S.~Faby, M.~Pastor, J.~Frandon, J.~Erath, J.~P. Beregi, and D.~Dabli, ``Comparison of low-energy virtual monoenergetic images between photon-counting CT and energy-integrating detectors CT: A phantom study,''
\textit{Diagnostic and Interventional Imaging} \textbf{105}, 311--318 (2024). doi:10.1016/j.diii.2024.02.009.

\bibitem{Bhattarai2025}
M.~Bhattarai, R.~K. Panta, W.~P. Segars, E.~Abadi, and E.~Samei, ``Development of a customizable model for spectral photon-counting detector CT,''
\textit{Medical Physics} \textbf{52}, e70195 (2025). doi:10.1002/mp.70195.

\bibitem{Keeler2024}
A.~Keeler, M.~Lehmann, J.~Luce, M.~Kaur, J.~Roeske, and H.~Kang, ``Technical note: TIGRE-DE for the creation of virtual monoenergetic images from dual-energy cone-beam CT,''
\textit{Medical Physics} \textbf{51}, 2975--2982 (2024). doi:10.1002/mp.17002.

\bibitem{Keeler2025}
A.~Keeler, J.~Luce, M.~Lehmann, J.~C. Roeske, and H.~Kang, ``Fast, automated optimization of virtual monoenergetic images with the dual-energy image synthesizer for cone-beam CT,''
\textit{Journal of Applied Clinical Medical Physics} \textbf{26}, e70083 (2025). doi:10.1002/acm2.70083.

\bibitem{Wu2022}
M.~Wu, P.~FitzGerald, J.~Zhang, W.~P. Segars, H.~Yu, Y.~Xu, and B.~De~Man, ``XCIST---an open access X-ray/CT simulation toolkit,''
\textit{Physics in Medicine \& Biology} \textbf{67}, 194002 (2022). doi:10.1088/1361-6560/ac9174.

\bibitem{ClarkBadea2023}
D.~P. Clark and C.~T. Badea, ``MCR toolkit: A GPU-based toolkit for multi-channel reconstruction of preclinical and clinical X-ray CT data,''
\textit{Medical Physics} \textbf{50}, 4775--4796 (2023). doi:10.1002/mp.16532.

\bibitem{Faby2015}
S.~Faby, S.~Kuchenbecker, S.~Sawall, D.~Simons, H.-P. Schlemmer, M.~Lell, and M.~Kachelrie{\ss}, ``Performance of today's dual energy CT and future multi energy CT in virtual non-contrast imaging and in iodine quantification: A simulation study,''
\textit{Medical Physics} \textbf{42}, 4349--4366 (2015). doi:10.1118/1.4922654.

\bibitem{Solomon2012}
J.~B. Solomon, O.~Christianson, and E.~Samei, ``Quantitative comparison of noise texture across CT scanners from different manufacturers,''
\textit{Medical Physics} \textbf{39}, 6048--6055 (2012). doi:10.1118/1.4752209.

\bibitem{Winslow2017}
J.~Winslow, Y.~Zhang, and E.~Samei, ``A method for characterizing and matching CT image quality across CT scanners from different manufacturers,''
\textit{Medical Physics} \textbf{44}, 5705--5717 (2017). doi:10.1002/mp.12554.

\bibitem{Lee2023}
O.~Lee,
``Likelihood-based bilateral filters for pre-estimated basis sinograms using photon-counting CT,''
\textit{Medical Physics} \textbf{50}, 2733--2758 (2023).
doi:10.1002/mp.16251.

\bibitem{LeeKim2025}
O.~Lee and J.~Kim,
``Noise-matched total-likelihood-based bilateral filter: Experimental feasibility in a benchtop photon-counting CBCT system,''
\textit{Physica Medica} \textbf{130}, 104901 (2025).
doi:10.1016/j.ejmp.2025.104901.

\bibitem{Leng2011}
S.~Leng, L.~Yu, J.~Wang, J.~G. Fletcher, C.~A. Mistretta, and C.~H. McCollough, ``Noise reduction in spectral CT: Reducing dose and breaking the trade-off between image noise and energy bin selection,''
\textit{Medical Physics} \textbf{38}, 4946--4957 (2011). doi:10.1118/1.3609097.

\bibitem{Leng2015}
S.~Leng, L.~Yu, J.~G. Fletcher, and C.~H. McCollough, ``Maximizing iodine contrast-to-noise ratios in abdominal CT imaging through use of energy domain noise reduction and virtual monoenergetic dual-energy CT,''
\textit{Radiology} \textbf{276}, 562--570 (2015). doi:10.1148/radiol.2015140857.

\bibitem{Long2014}
Y.~Long and J.~A. Fessler, ``Multi-material decomposition using statistical image reconstruction for spectral CT,''
\textit{IEEE Transactions on Medical Imaging} \textbf{33}, 1614--1626 (2014). doi:10.1109/TMI.2014.2320284.

\bibitem{Schmidt2017}
T.~G. Schmidt, R.~F. Barber, and E.~Y. Sidky,
``A spectral CT method to directly estimate basis material maps from experimental photon-counting data,''
\textit{IEEE Transactions on Medical Imaging} \textbf{36}, 1808--1819 (2017).
doi:10.1109/TMI.2017.2696338.

\bibitem{Gong2020}
H.~Gong, S.~Tao, K.~Rajendran, W.~Zhou, C.~H. McCollough, and S.~Leng,
``Deep-learning-based direct inversion for material decomposition,''
\textit{Medical Physics} \textbf{47}, 6294--6309 (2020).
doi:10.1002/mp.14523.

\bibitem{Mistretta2006}
C.~A. Mistretta, O.~Wieben, J.~Velikina, W.~Block, J.~Perry, Y.~Wu, K.~Johnson, and Y.~Wu, ``Highly constrained backprojection for time-resolved MRI,''
\textit{Magnetic Resonance in Medicine} \textbf{55}, 30--40 (2006). doi:10.1002/mrm.20772.

\bibitem{Johnson2008}
K.~M. Johnson, J.~Velikina, Y.~Wu, S.~Kecskemeti, O.~Wieben, and C.~A. Mistretta, ``Improved waveform fidelity using local HYPR reconstruction (HYPR LR),''
\textit{Magnetic Resonance in Medicine} \textbf{59}, 456--462 (2008). doi:10.1002/mrm.21505.

\bibitem{BlackBasisVMI}
D.~Black, S.~Naidu, H.~Khodajou-Chokami, and S.~Molloi,
``Unified projection-domain material decomposition for energy-integrating and photon-counting CT,''
submitted (2026); arXiv preprint arXiv:2610.30440.

\bibitem{Whiting2006}
B.~R. Whiting, P.~Massoumzadeh, O.~A. Earl, J.~A. O'Sullivan, D.~L. Snyder, and J.~F. Williamson,
``Properties of preprocessed sinogram data in X-ray computed tomography,''
\textit{Medical Physics} \textbf{33}, 3290--3303 (2006).
doi:10.1118/1.2230762.

\bibitem{Feldkamp1984}
L.~A. Feldkamp, L.~C. Davis, and J.~W. Kress, ``Practical cone-beam algorithm,''
\textit{Journal of the Optical Society of America A} \textbf{1}, 612--619 (1984). doi:10.1364/JOSAA.1.000612.

\bibitem{Agostinelli2003}
S.~Agostinelli \textit{et al.}, ``Geant4---a simulation toolkit,''
\textit{Nuclear Instruments and Methods in Physics Research Section A} \textbf{506}, 250--303 (2003).
doi:10.1016/S0168-9002(03)01368-8.

\bibitem{Allison2016}
J.~Allison \textit{et al.}, ``Recent developments in Geant4,''
\textit{Nuclear Instruments and Methods in Physics Research Section A} \textbf{835}, 186--225 (2016).
doi:10.1016/j.nima.2016.06.125.

\bibitem{Gammex472}
Gammex Inc., ``Dual energy CT phantom: Ca and I contrast quality control, Gammex 472,'' product brochure (Gammex Inc.,
Middleton, WI; distributed by JRT Associates),
\url{http://jrtassociates.com/pdfs/472_DECTPhantom2.pdf}
(accessed Aug.~17, 2026).

\bibitem{Segars2010}
W.~P. Segars, G.~Sturgeon, S.~Mendonca, J.~Grimes, and B.~M.~W. Tsui, ``4D XCAT phantom for multimodality imaging research,''
\textit{Medical Physics} \textbf{37}, 4902--4915 (2010). doi:10.1118/1.3480985.

\bibitem{Samei2019}
E.~Samei, D.~Bakalyar, K.~L. Boedeker, S.~Brady, J.~Fan, S.~Leng, K.~J. Myers, L.~M. Popescu, J.~C. Ramirez~Giraldo, F.~Ranallo, J.~Solomon, J.~Vaishnav, and J.~Wang, ``Performance evaluation of computed tomography systems: Summary of AAPM Task Group 233,''
\textit{Medical Physics} \textbf{46}, e735--e756 (2019). doi:10.1002/mp.13763.

\bibitem{NISTXCOM}
M.~J. Berger, J.~H. Hubbell, S.~M. Seltzer, J.~Chang, J.~S. Coursey,
R.~Sukumar, D.~S. Zucker, and K.~Olsen,
``XCOM: Photon Cross Sections Database (version 1.5),'' NIST Standard Reference Database 8, \url{https://physics.nist.gov/xcom},
National Institute of Standards and Technology, Gaithersburg, MD (2010).
doi:10.18434/T48G6X.

\bibitem{Tomasi1998}
C.~Tomasi and R.~Manduchi, ``Bilateral filtering for gray and color images,'' in \textit{Proceedings of the Sixth
International Conference on Computer Vision} (IEEE, 1998), pp.~839--846. doi:10.1109/ICCV.1998.710815.

\bibitem{He2013}
K.~He, J.~Sun, and X.~Tang, ``Guided image filtering,''
\textit{IEEE Transactions on Pattern Analysis and Machine Intelligence} \textbf{35}, 1397--1409 (2013). doi:10.1109/TPAMI.2012.213.

\bibitem{BasisSimulatorZenodo}
D.~Black, H.~Khodajou-Chokami, and S.~Molloi, ``BasisSimulator.jl,'' version 0.16.6 [software], Zenodo (2026).
doi:10.5281/zenodo.24092803.

\end{thebibliography}
\end{document}